\documentclass[bibyear]{aa}  

\usepackage{graphicx}
\usepackage{txfonts}
\usepackage{natbib}
\bibpunct{(}{)}{;}{a}{}{,} 
\usepackage{booktabs}
\usepackage{multicol}
\usepackage{graphicx}
\usepackage{fancyhdr}
\usepackage[colorlinks=true,linkcolor=blue,citecolor=blue]{hyperref}
\usepackage{amsmath}	
\usepackage{amssymb}	
\usepackage[inter-unit-product=\cdot]{siunitx}
\usepackage{enumerate}
\usepackage{multirow}
\usepackage{mathtools}
\usepackage{comment}
\usepackage{longtable}
\usepackage{tabularx}
\usepackage{xcolor} 
\usepackage{ulem} 
\usepackage{comment}
\usepackage{cuted}
\usepackage{soul}
\usepackage{longtable}

\newcommand{\fastcluster}[1]{{\sc fastcluster}}
\newcommand{\sevn}[1]{{\sc sevn}}
\newcommand{\pagn}[1]{{\fontfamily{lmtt}\selectfont pAGN}}
\newcommand{\tsunami}[1]{{\sc tsunami}}
\newcommand{\princess}[1]{Princess}
\newcommand{\mcfacts}[1]{{\sc McFacts}}

\newcommand{\orcidicon}[1]{\href{https://orcid.org/#1}{\includegraphics[width=11pt]{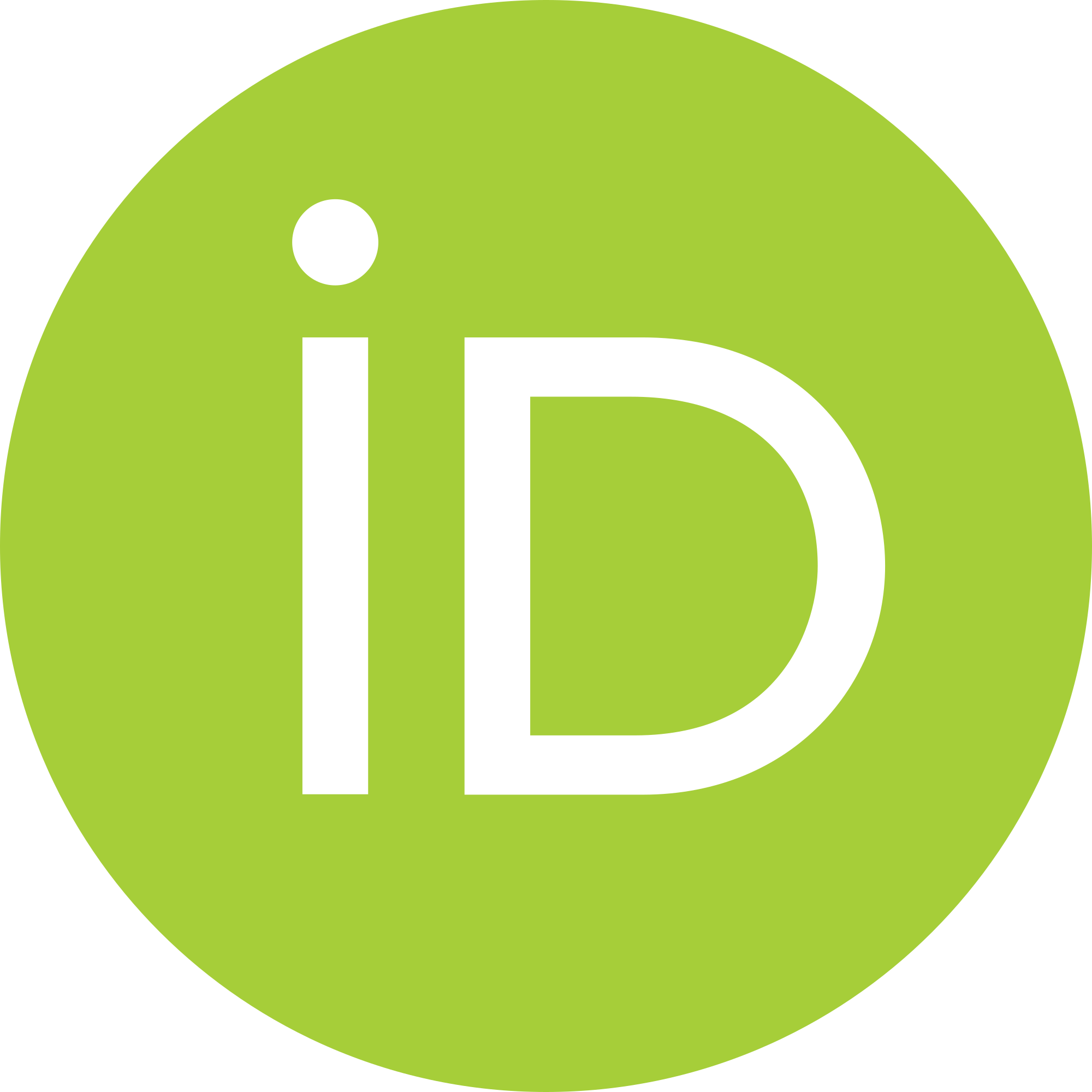}}}
\newcommand{\orcid}[1]{\href{https://orcid.org/#1}{\protect\orcidicon{#1}}}

\DeclareSIUnit\year{yr}
\DeclareSIUnit\au{AU}
\DeclareSIUnit\parsec{pc}
\DeclareSIUnit\erg{erg}

\defcitealias{hurley2002}{H02}
\defcitealias{iorio2023}{I23}

\newcommand{\Gaia}{{\it Gaia}}

\begin{document} 

\title{Exploring black hole natal kicks with \Gaia{} DR4}

   \author{Michela Mapelli
   \thanks{e-mail: \href{mailto:mapelli@uni-heidelberg.de}{mapelli@uni-heidelberg.de}}\inst{1,2,3,4}\orcid{0000-0001-8799-2548},
   Daniel Mar\'in Pina\inst{1,2}\orcid{0000-0001-6482-1842}, 
    Stefano Rinaldi\inst{1,2}\orcid{0000-0001-5799-4155},
    Cecilia Sgalletta\inst{1,2}\orcid{0009-0003-7951-4820},
      Lukas~M.~da~Silva~Fl\"ugel\inst{1,2}\orcid{0009-0002-9748-914X},
     Christian Burt\inst{1,2}\orcid{0009-0008-2061-4946}, 
     Laura Hegeler\inst{1,2}\orcid{}, 
     Giuliano~Iorio\inst{5}\orcid{0000-0003-0293-503X},
    Amedeo~Romagnolo \inst{1,2,3}\orcid{0000-0001-9583-4339},
         Lucas de S\'a\inst{1,2}\orcid{0000-0003-3109-9042} 
} 
    \authorrunning{M. Mapelli et al.}
    \titlerunning{Exploring black hole natal kicks with \Gaia{} DR4}
    \institute{
      $^{1}$Universit\"at Heidelberg, Zentrum f\"ur Astronomie (ZAH), Institut f\"ur Theoretische Astrophysik, Albert-Ueberle-Str. 2, 69120,\\ $^{\,}$ Heidelberg, Germany\\
    $^{2}$Universit\"at Heidelberg, Interdisziplin\"ares Zentrum f\"ur Wissenschaftliches Rechnen, Heidelberg, Germany\\
    $^{3}$Physics and Astronomy Department Galileo Galilei, University of Padova, Vicolo dell'Osservatorio 3, I--35122, Padova, Italy\\
    $^{4}$INAF - Osservatorio Astronomico di Padova, Vicolo dell’Osservatorio 5, I-35122, Padova, Italy\\
    $^{5}$\textcolor{black}{Departament de Física Quàntica i Astrofísica, Institut de Ciències del Cosmos, Universitat de Barcelona, Martí i Franquès 1, E-08028 Barcelona, Spain}\\
    }

   \date{Received XXX / Accepted YYY}

 
  \abstract{
  \Gaia{} DR4 has  delivered a catalog of 26 black hole (BH) binaries with low-mass stellar companions.   Here,  we present a large set of new binary population-synthesis simulations aimed at investigating the formation of such systems. Specifically, we focus on the role of natal kicks. In our strong-natal-kick (SK) models, we sample BH natal kicks from the distribution inferred from Galactic young pulsars, whereas in our weak-natal-kick (WK) models we reduce the kick magnitude by the fallback fraction. We also explore  different assumptions  for metallicity, mass-transfer stability criteria, common-envelope efficiency parameter $\alpha{}$, accretion efficiency, and angular-momentum transport during mass transfer. We estimate the distribution of masses, eccentricities, and orbital periods of  BH binaries, as well as the number of \Gaia{} DR4 detections for each model. We find that natal kicks and metallicity are the most important factors governing the properties of BH binaries in our simulations.  Models with SKs efficiently produce BH binaries with high eccentricity, especially for orbital periods of several hundred to several thousand days, similar to the observed \Gaia{} BHs. The mass function of dormant BHs in the SK models has a sharp peak at $\sim{8-10}$ M$_\odot$ — consistent with the results of \Gaia{} DR4 —, whereas it peaks at higher masses ($>15$ M$_\odot$) in the WK models, even if we start from the same phenomenological mass model. At low metallicity, both the SK and the WK models produce a larger number of high-mass ($30-40$ M$_\odot$) BHs than at high metallicity, because of the lower mass-loss rate. Such masses are compatible with the two massive \Gaia{} BHs with metal-poor companions (BH3 and BH15). The range of expected \Gaia{} DR4 detections is $N_{\rm det}\sim{}20-160$ for our SK models and $\sim{480-2080}$ for our WK models. These results indicate that a significant fraction of Galactic BHs is born with non-negligible natal kicks. 

}

   \keywords{stars: black holes -- stars: binaries -- black hole physics -- methods: numerical }

   \maketitle
%

\section{Introduction}


Asymmetric mass ejection during core collapse imparts a natal kick to neutron stars and black holes (BHs) because of linear momentum conservation \citep{janka2012,tauris2015,burrows2021,nagarajan2025kick}. Asymmetric neutrino emission or baryonic matter ejecta can both contribute to the kick. Magnetic fields possibly play an important role: BHs formed from the collapse of rapidly rotating massive stars (collapsars) threaded by strong large-scale magnetic fields can acquire large natal kicks of $10^2-10^3$ km s$^{-1}$ \citep{li2026kick}. If the compact object forms in a binary system, the kick changes the semi-major axis, the eccentricity and the orbital-plane inclination of the binary system,  misaligning the binary component spins; it can even unbind the binary system. In the case of a binary system, even a completely symmetric mass loss results in a kick, the so called Blaauw kick \citep{blaauw1961}.

Neutron star kicks can be inferred  by tracing the proper motion of young Galactic pulsars \citep{hobbs2005,igoshev2020,disberg2025}. The most widely accepted results hint toward a lognormal distribution with average $\mu{}=5.60\pm{}0.12$ and standard deviation $\sigma{}=0.68\pm{0.10}$ \citep{disberg2025}. However, specific classes of systems, such as neutron stars born via electron-capture supernovae and ultra-stripped supernovae \citep{tauris2015,beniamini2016} might deviate from this general distribution and have lower kicks \citep{shariat2026b}. For BHs, obtaining constraints is  more challenging, because Galactic X-ray binaries are the only sample currently available for an indirect estimate of the kick \citep{gualandris2005,fragos2009,repetto2017,atri2019,nagarajan2025kick,dashwood-brown2026}.

Here, we show that dormant BH binaries might provide independent, complementary constraints to 
natal kicks \citep{mapelli2026}. Dormant BH binaries are X-ray quiescent binary systems comprising a BH and a stellar companion \citep{zeldovich1966,trimble1969}. They are a growing sample of observed systems, complementary to binary BHs observed via gravitational waves \citep{abacGWTC5}. Dedicated  surveys have identified several dormant BH candidates with low-mass star companions in globular clusters \citep{giesers2018,giesers2019,saracino2022,saracino2023,elbadry2022,whitaker2026} and a few dormant BHs with O-/B-type companions, including HD~130298 in the Milky Way \citep{mahy2022} and VFTS243 and VFTS~812  in the Large Magellanic Cloud \citep{shenar2022,deshmukh2026}. Several additional candidates remain debated \citep{thompson2019,jayasinghe2021,bodensteiner2022,zak2023,chakrabarti2023,nambena2026}, while a number of long-standing candidates were recently reclassified as BH impostors \citep{muellerhorn2026}. 

The recent fourth \Gaia{} data release (\Gaia{} DR4) reports 23 new confident dormant BHs \citep{gaiaDR4}, which add to three previously confirmed systems \citep{chakrabarti2023,elbadry2023,elbadry2023b,tanikawa2023,panuzzo2024}. Such dormant BHs have prompted a lot of work from theorists, trying to understand whether their orbital properties are compatible with isolated binary evolution \citep{breivik2017,wiktorowicz2020,chawla2022,shikauchi2022,shahaf2023,elbadry2024,gilkis2024,iorio2024,chawla2025,olejak2025,mapelli2026}, hierarchical triples \citep{hayashi2023,generozov2024,li2024,li2026}, or dynamical formation  in star clusters \citep{rastello2023,dicarlo2024,marin2024,tanikawa2024,tanikawa2024NS,nagarajan2025,chattopadhyay2025,marin2026}. \citet{mapelli2026} have shown that natal kicks leave a characteristic signature on the distribution of dormant BH binaries. If natal kicks are predominantly low, we expect a numerous population of dormant BH binaries with long orbital periods ($\gg{}10^3$ days) and possibly low eccentricities, whereas if most BHs receive strong natal kicks most long-orbital period systems become unbound during core-collapse supernovae. Moreover, if BH kicks are strong, similar to neutron star kicks, most dormant BH binary systems have high eccentricities as a result of the kick. 


Here, we run binary population synthesis simulations with our code Stellar EVolution for N-body (\textsc{sevn}, \citealt{spera2019,mapelli2020,iorio2023}) and compare the simulated population with the \Gaia{} catalog. We consider two very different assumptions for BH natal kicks: in the first set of models, we assume that BHs' natal kicks come from the same distribution as neutron stars kicks, i.e. a log-normal distribution with mean $\mu=5.60$ and standard deviation $\sigma{}=0.68$ \citep[][hereafter DM25]{disberg2025}. We dub these models strong-natal-kick (SK) models. In the second set of models, we draw BH natal kicks from the DM25 distribution but then we reduce them by a factor $\propto{}(1-f_{\rm fb})$, where $f_{\rm fb}$ is the fraction of matter that falls back onto the compact remnant after the initial bounce shock ($f_{\rm fb}=1$ for a completely failed supernova). We name them weak kick (WK) models. We show that the assumed natal kick model has a strong impact not only on the orbital properties of dormant BHs but also on the number of detectable systems. 

This paper is organized as follows. In Section~\ref{sec:methods}, we describe our simulations and Bayesian inference framework, Section~\ref{sec:results} describes our main results. In Section~\ref{sec:discussion}, we discuss the number of detections and mixing fractions between SK and WK systems. Finally,  Section~\ref{sec:summary} summarizes our main takeaways.

\section{Methods}\label{sec:methods}

\subsection{Population synthesis with \sevn{}}
We employ the binary population-synthesis code \sevn{}, which evolves stellar properties through on-the-fly interpolation of pre-computed stellar tracks \citep{spera2017,spera2019,mapelli2020,iorio2023}.  Hence, \sevn{} allows us to use up-to-date stellar evolution models and to compare different models by changing input evolutionary tracks, without the need to modify the code structure. The stellar tracks adopted here were computed with \textsc{parsec} down to $0.7$ M$_\odot$ \citep{bressan2012,costa2025,nguyen2025}. In particular, these tracks incorporate an accurate treatment of stars near or exceeding a zero-age main sequence mass of 100 M$_\odot$, adopt a large overshooting parameter ($\Lambda_{\rm ov}=0.5$) that results in 
relatively large stellar cores \citep[in agreement with recent findings, e.g.,][]{lechien2026}, 
and implement a radiation-driven wind scheme \citep{graefener2008,chen2015} that accounts for the dependence of mass loss on the electron-scattering Eddington ratio $\Gamma_{\rm e}=L/L_{\rm Edd}$ (where $L$ and $L_{\rm Edd}$ denote the luminosity and Eddington luminosity, respectively). The lowest-mass stars ($0.1<m_\ast{}/{\rm M}_\odot<0.7$ M$_\odot$), not available in the \textsc{parsec} tracks, are modeled as described by \cite{hurley2000}.  

To remap the final mass of the star into a BH mass we use the simplified rapid model  by \cite{fryer2012}, incorporating the updates by  \cite{mapelli2020} as to proto-neutron star masses, neutrino mass loss, and (pulsational) pair instability supernovae. The rapid core-collapse supernova model  should only be regarded  as a phenomenological model to roughly describe the impact of metallicity on BH masses, with lower metallicities leading to higher maximum BH masses \citep{mapelli2009,mapelli2010,belczynski2010}. 
Binary evolution is handled in \sevn{} through semi-analytical prescriptions; a comprehensive description of the code can be found in \citet{iorio2023}. Taken together, these ingredients yield a stellar radius evolution that differs substantially from \textsc{bse} predictions \citep[see, e.g., Fig.~7 of][]{iorio2023}, and produce a markedly distinct BH mass function even when an identical core-collapse supernova prescription is applied \citep[see][for a detailed discussion and comparison]{iorio2023}.   In what follows, we outline the principal differences between the default \sevn{} configuration of \citet{iorio2023} and the setup adopted in this work. 

The properties of our models are summarized in Appendix~\ref{app:tables} (Tables~\ref{tab:model1}, \ref{tab:model2}, \ref{tab:model3}). 

\subsection{Natal kicks}
Here, we compare two alternative models for the natal kick. Strong-kick (SK) models assume that the natal kicks of both BHs and neutron stars follow a lognormal distribution with mean value $\mu=5.60$ and standard deviation $\sigma{}=0.68$, adopting the fit by \citet[][hereafter DM25]{disberg2025} to the proper motion of young Galactic pulsars \citep{hobbs2005}. This distribution peaks at 150--200~km~s$^{‑1}$. Weak-kick (WK) models start from the same distribution as DM25 but then correct the kick values by accounting for the fallback parameter,  namely 
$v_k=(1 - f_{\rm fb})\,{}v_{\rm DM25}$, where $v_{\rm DM25}$ is a random number derived from the DM25 lognormal distribution and $f_{\rm fb}$ is the is the fraction (from 0
to 1) of the stellar envelope mass that falls back \citep{fryer2012}. For both the SK and WK models, we also include Blaauw kicks \citep{blaauw1961}. 

\subsection{Mass transfer and angular momentum transport}

Mass transfer via stellar winds and Roche-lobe overflow is treated following the formalism described by \citet{iorio2023}, and largely based on \citet{hurley2002}. In the Roche-lobe overflow case, the accretion rate onto a non-degenerate accretor is given by $\dot{M}=f_{\rm a}\,{}|\dot{M}_{\rm d}|$, where $\dot{M}_{\rm d}$ is the donor mass-loss rate and $f_{\rm a}\in{}[0,1]$ is a constant accretion efficiency. For compact object accretors, the accretion rate is capped at the Eddington limit. Here we assume two possible values for non-compact accretors: $f_{\rm a}=0.0$ and $0.5$. 

When $f_{\rm a}<1$, mass transfer is non-conservative and the system loses angular momentum. We explore two angular momentum loss prescriptions: isotropic re-emission (hereafter, Isot) and Jeans mode (hereafter, Jeans). Under isotropic re-emission, angular momentum is carried away as an isotropic wind from the accretion disk, with the orbital angular momentum loss scaling as $\Delta{}J\propto{}\Delta{}M\,{}M_{\rm d}/(M_{\rm a}+M_{\rm d})$, where $\Delta{}M$ is the ejected mass, $M_{\rm d}$ the donor mass, and $M_{\rm a}$ the accretor mass. In the Jeans mode, the wind is instead ejected isotropically from the vicinity of the donor, giving $\Delta{}J\propto{}\Delta{}M\,{}M_{\rm a}/(M_{\rm a}+M_{\rm d})$. Because $M_{\rm a}\ll{}M_{\rm d}$ in our configuration, the Isot prescription drives  greater angular momentum losses and hence more efficient orbital shrinking compared to the Jeans mode. 


\subsection{Common-envelope evolution}
In \sevn{} and other population-synthesis codes, mass transfer via Roche-lobe overflow is assumed to become unstable when the donor-to-accretor mass ratio is above a given threshold $q_{\rm c}$, whose value depends on the properties of the donor. Here, we compare two sets  of $q_{\rm c}$ values, listed in Table~\ref{tab:qc}. In the \citetalias{iorio2023} set main-sequence and Hertzsprung-gap donors are assumed to be always stable, regardless of the mass ratio ($q_{\rm c}=\infty{}$), whereas in the \citetalias{hurley2002} $q_{\rm c}=3$ and $4$ for main-sequence and Hertzsprung-gap donors, respectively. The other thresholds are set in the same way as described by \citet{hurley2002}. The difference between \citet{hurley2002} and \citet{iorio2023} is important for \Gaia{} BHs, because these systems were born with a large mass ratio: \citet{iorio2023} allow  more systems to survive a case A or early case B  mass transfer episode and lead to tight binary systems.

\begin{table}[htbp] 
    \caption{Summary of the adopted $q_c$ values. \citetalias{hurley2002} and \citetalias{iorio2023} refer to the fiducial $q_c$ values by \citet{hurley2002} and \citet{iorio2023}, respectively.}
    \renewcommand{\arraystretch}{1.2}
    \begin{tabular}{lcc}
    \hline   
        Donor Type & \citetalias{hurley2002} & \citetalias{iorio2023} \\
    \hline
    Main Sequence & 3.0 & $\infty{}$ \\
    Hertzsprung Gap & 4.0 & $\infty{}$ \\
    First Giant Branch & Eq.~57 \citetalias{hurley2002} & Eq.~57 \citetalias{hurley2002}\\
    Core He Burning & 3.0 & 3.0 \\
        Asymptotic Giant Branch & Eq.~57  \citetalias{hurley2002} & Eq.~57  \citetalias{hurley2002}\\

    He Main Sequence & 3.0 & 3.0\\
    He Hertzsprung Gap & 0.784 & 0.784\\
    He Giant Branch & 0.784 & 0.784 \\
    White Dwarf & 0.628 & 0.628\\
    Neutron Star/BH & 0.0 & 0.0 \\
    \hline
\end{tabular}
\label{tab:qc}
\end{table}

We assume that mass transfer becomes unstable not only if the donor-to-accretor mass ratio is above the critical value $q_{\rm c}$, but also if the binary becomes a contact system (i.e., both binary components fill their Roche lobe) and if there is a collision at periastron (i.e., if the sum of the radii of the two binary components is larger than the periastron distance).

When mass transfer becomes unstable, the final fate of the system depends once more on the properties of the donor. If the donor is a main-sequence, an Hertzsprung-gap, a He main-sequence, a neutron star, or a BH, the binary system merges. In the other cases, we assume that the system starts common-envelope evolution. We model common-envelope evolution with the $\alpha{}$ formalism in the version detailed by \cite{hurley2002}. Here, $\alpha{}$ is an efficiency parameter, describing what fraction of the orbital energy released during the inspiral of the cores is converted into energy available to unbind the envelope. In our models, we consider values of $\alpha{}=0.1,$ 0.5, 1 (fiducial model), 2, 3, 5, 7, 10, 15. Values of  $\alpha{}>1$ are  unphysical according to the original definition of this parameter. They are usually included in population-synthesis simulations with the idea of taking into account additional sources of energy (e.g., recombination, nuclear reactions, outflows), which are not included in the traditional $\alpha{}-$formalism \citep[e.g.,][]{zorotovic2011,ivanova2013,giacobbo2018,fragos2019,elbadry2023b,liz2026}.

\subsection{Initial conditions}

We sample the masses of the primary star ($M_1$) from a Kroupa initial mass function \citep{kroupa2001}  $\mathcal{F}(M_1) \propto M_{1}^{-2.3}$, in a range between $15$ and $150\,{} \text{M}_\odot$. We do not simulate lower-mass primary stars because we are only interested in BH progenitors.

We draw the secondary star mass ($M_2$) within the range $[0.1, 150]\,{} {\rm M}_{\odot}$ from the distribution $\mathcal{F}(q) \propto q^{-0.1}$, where $q=M_2/M_1$ \citep{sana2012} and 
 $0.01 \leq q \leq 1 $.

The orbital periods and eccentricities are also drawn from the distributions derived by \cite{sana2012}, by fitting the properties of a sample of O-type binary stars in open clusters. Specifically, we randomly sample the orbital periods $P_{\rm orb}$ and the eccentricities $e$ from the distributions $\mathcal{F}(P_{\rm orb}) \propto (\log P_{\rm orb})^{-0.55}$, 
with $0.15 \leq \log{\left(P_{\rm orb}/{\rm d}\right)} \leq 5.5$,  
and $\mathcal{F}(e) \propto e^{-0.42}$, with $0\leq e \leq 1-\left(P/2 \ \mathrm{days}\right)^{-2/3}$, following the correction by \cite{moe2017}. 

We sample $10^{7}$ binaries and use them as initial conditions for each considered run. We run two different metallicities ($Z=0.014$ and 0.00014) and simulate each binary system for 1 Gyr. Here, we choose to focus only on old binary systems and refer to the companion paper by \citet{lopezoller2026b} for the study of BH--OB type stars. 

For each model we run two realizations, one with natal natal kicks sampled from the lognormal distribution by \citet[][hereafter SK models]{disberg2025} and the second realization obtained by sampling the natal kicks from the same distribution and then reducing them by the amount of fallback (hereafter WK models). 

\subsection{Detectability}
\label{ssec:gaiamock}

For every simulated dormant BH, we derive the absolute $G$ magnitude of the companion from its luminosity and effective temperature, adopting the bolometric corrections of \citet{Flower1996} with the revisions of \citet{Torres2010}, together with the color transformations by \citet{Jordi2010}. We then randomly generate the positions of each simulated BH by sampling them from a Besan\c{c}on model of the Solar neighborhood \citep{robin2012} up to a heliocentric distance of 3 kpc, which is approximately the volume inside which \Gaia{} DR4 can detect BH binaries. 
We also assign a metallicity to each simulated BH from the same model.  To obtain a larger statistical sample, we repeat the random generation of the distance and metallicity 10 times per each simulated BH binary. Hence, we have 10 different realisations per each binary. We describe the adopted Besan\c{c}on model in Appendix~\ref{app:besancon}. 

We then estimate the probability that each simulated BH is detected in \Gaia{} DR4 by using \textsc{gaiamock} \citep{gaiamock}. This code forward-models both the \Gaia{} epoch astrometry and the pipeline that processes astrometric binaries, fitting the mock data with a simplified version of the sequence of astrometric models adopted in DR3. Each source is initially fitted with a single-star model. 
A source is considered detected if it is assigned an orbital solution that satisfies the quality criteria imposed on the astrometric orbits released in DR3. The resulting mock catalog is therefore analogous to the DR3 astrometric orbit catalog, but with the longer time baseline of DR4. Because \textsc{gaiamock} adopts the DR3 epoch uncertainties and quality cuts, the probabilities we derive are probably conservative. We note one limitation: \textsc{gaiamock} models only whether an astrometric orbit is detected, which is correlated with, but not identical to, the procedure used to vet dormant BHs in DR4. For example, it makes no prediction about the detection of spectroscopic binaries (like \Gaia{} BH4).

\subsection{Mixing fractions}\label{sec:calc_fmix}

Here we describe how we estimated the mixing fractions $f_{\rm mix}$ between the strong and weak kick populations. For more details, we refer to the companion paper by \cite{marin2026b} Our method follows that developed by  \cite{Mandel2019}. We begin by describing each dormant BH by the vector 
    $\Vec{d} = \left(\log_{10}(P/1\,\mathrm{d}),\ e,\ m_{\rm BH},\ m_{\ast}\right)$, where $P$ denotes the orbital period, $e$ the eccentricity, $m_{\rm BH}$ the BH mass and $m_\ast$ the stellar companion mass. The observed sample $\{\Vec{d}_j\}_{j=1}^{N}$ is modeled as a mixture of systems that receive a strong kick (SK) and systems that receive a weak kick (WK). 
    According to our formalism, $f_{\rm mix}=1$ indicates that all dormant BHs form with SK, while $f_{\rm mix}=0$ corresponds to a population of dormant BHs formed with WK.

The likelihood reads
\begin{equation}
  \mathcal{L}(\Vec{d} \mid f_{\rm mix}) = \prod_{j=1}^{N} \frac{f_{\rm mix}\, p_{\rm SK}(\Vec{d}_j) + (1-f_{\rm mix})\, p_{\rm WK}(\Vec{d}_j)}{\alpha(f_{\rm mix})},
  \label{eq:likelihood}
\end{equation}
where $w_i \in [0, 1]$ denotes the DR4 detection probability of a simulated system, obtained as described in Sect.~\ref{ssec:gaiamock}, $\langle w_{\rm SK} \rangle$ and $\langle w_{\rm WK} \rangle$ are its averages over the two populations, and
  $\alpha(f_{\rm mix}) = f_{\rm mix}\, \langle w_{\rm SK} \rangle + (1-f_{\rm mix})\, \langle w_{\rm WK} \rangle$
gives the fraction of the full dormant BH population that is detected by \Gaia{}. The densities $p_{\rm SK}$ and $p_{\rm WK}$ are Gaussian kernel density estimates (KDEs) built from the simulated systems of each population, with bandwidths chosen according to Silverman's rule \citep{Silverman1986}, and convolved with the measurement uncertainties of the individual \Gaia{} BHs. To perform this convolution, we sample $P$, $e$ and the component masses of each \Gaia{} BH from their reported uncertainties and map these samples to $\Vec{d}$. To speed up the calculation, we fit the samples with a Gaussian mixture model, which makes the convolution with the Gaussian KDE analytic.

We assume a uniform prior, $\pi(f_{\rm mix}) = 1$ for $0 \le f_{\rm mix} \le 1$.  The posterior is then
\begin{equation}
  p(f_{\rm mix} \mid \Vec{d}) = \frac{\mathcal{L}(\Vec{d} \mid f_{\rm mix})\, \pi(f_{\rm mix})}{\mathcal{Z}},
  \label{eq:posterior}
\end{equation}
where $\mathcal{Z}=\int_0^1 \mathcal{L}(\Vec{d} \mid{} f_{\rm mix})\, \pi(f_{\rm mix})\, {\rm d}f_{\rm mix},$ is the evidence.
Finally, we caution that the total predicted detections are not included in the calculation of the mixing fraction $f_{\rm mix}$.

\section{Results}\label{sec:results}

\subsection{Natal kicks}\label{sec:kicks}

\begin{figure*}
    \centering
    \includegraphics[width=\columnwidth]{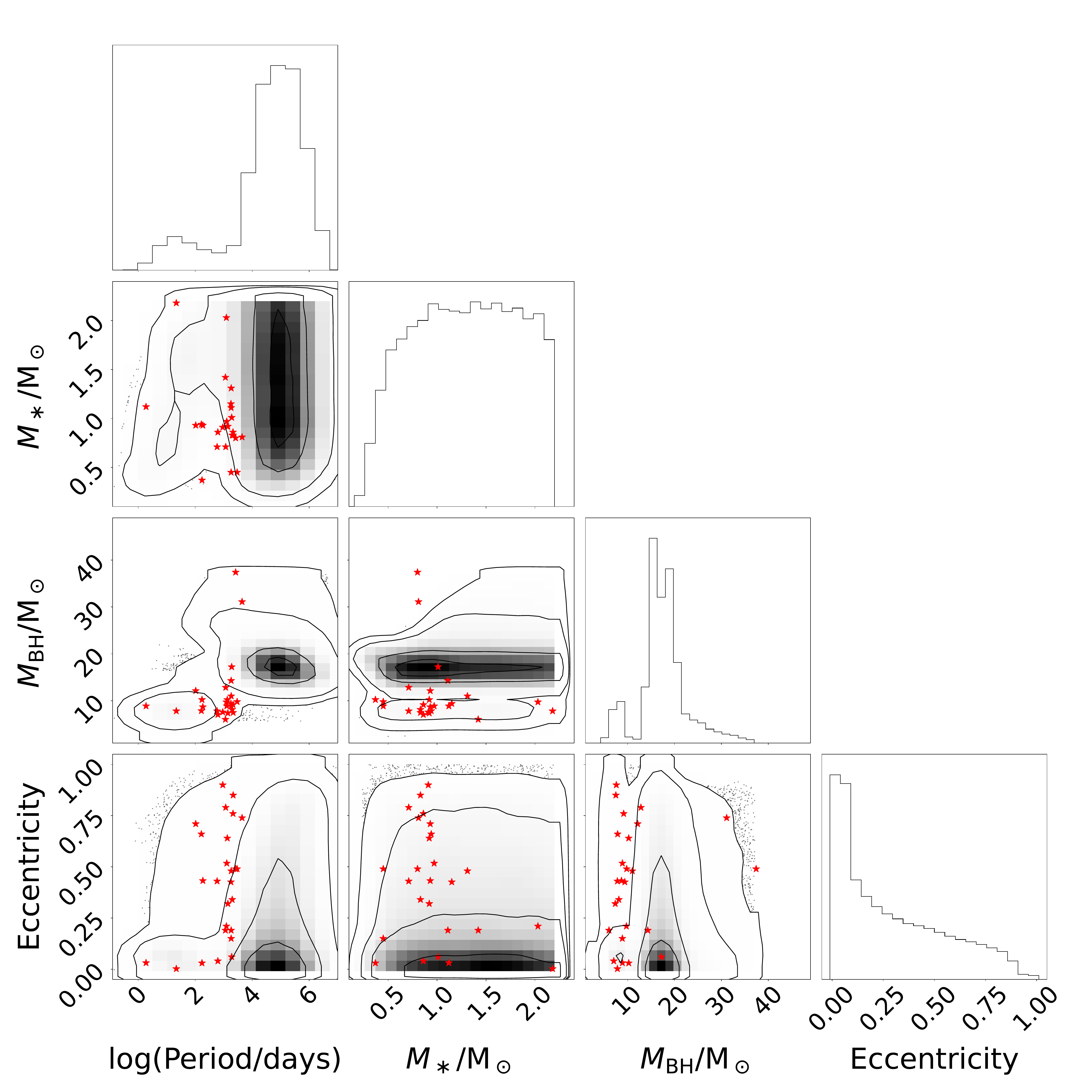}
    \includegraphics[width=\columnwidth]{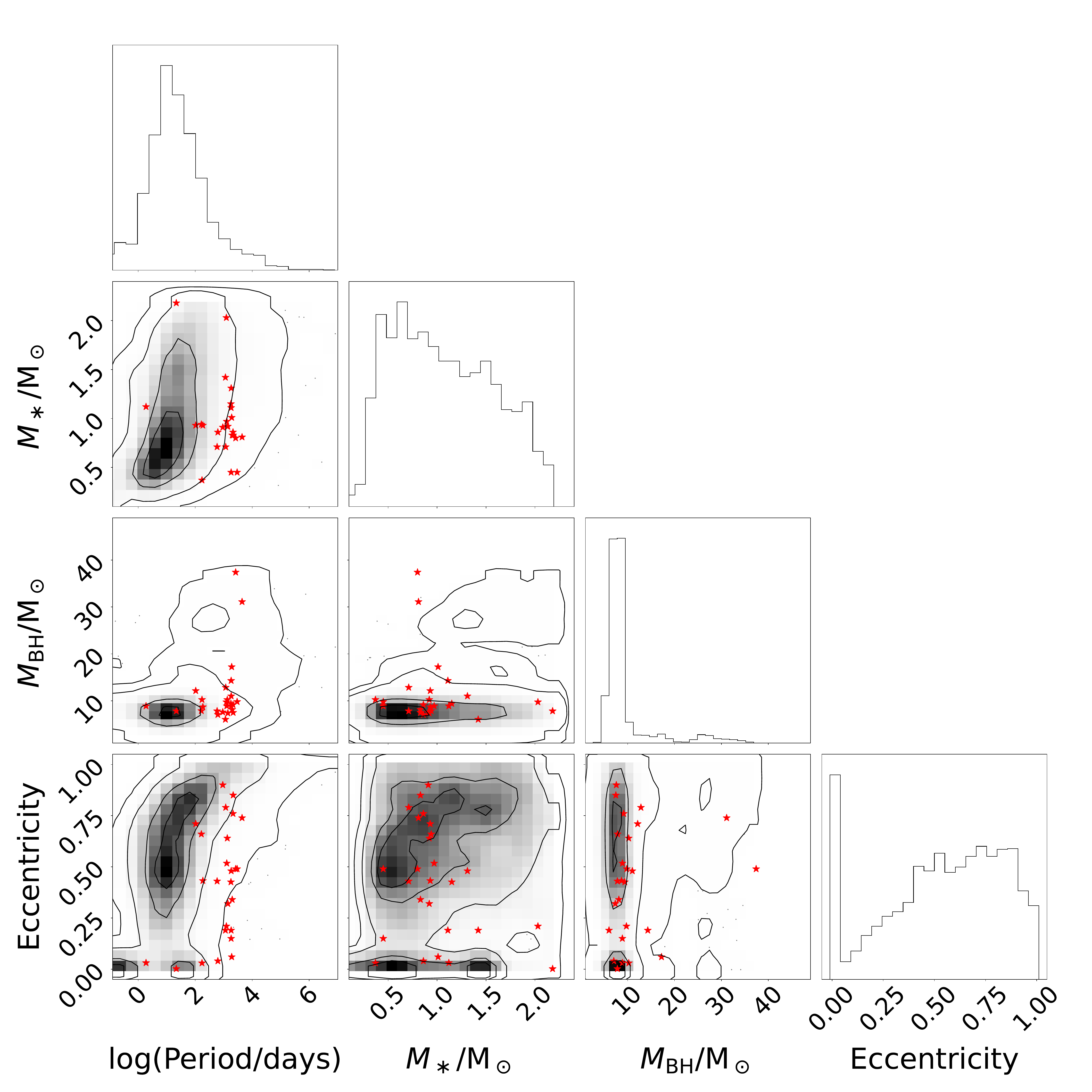}
    \caption{Corner plot showing the intrinsic orbital period, eccentricity, BH mass ($M_\mathrm{BH}$) and companion star mass ($M_\ast$) distributions in our fiducial model (A1).
    \textbf{Left: weak kicks (WKs); right: strong kicks (SKs)}. We show the  metallicity $Z=0.014$. The contour levels of this  and the other corner plots in this work show the 20\%, 50\%, and 90\% probability regions. The red stars in this and the other corner plots show the \Gaia{} DR4 dormant BH catalog \citep{gaiaDR4}. }
    \label{fig:modA1o}
\end{figure*}

Figure~\ref{fig:modA1o} shows the intrinsic distribution of orbital periods, eccentricities, BH and companion masses that we obtain for our fiducial model A1 with weak  (WKs, left) and  strong natal kicks (SKs, right). The WK and SK cases are very different if we consider the orbital period and eccentricity distributions. Models with WKs favor the formation of a large population of systems with long orbital periods ($\geq{}10^4$ days) and predominantly low eccentricities. These long orbital period systems almost disappear when we assume SKs, which unbind the loosest binaries. 

In contrast, models with SKs tend to have higher eccentricities. There is a clear correlation between eccentricity and period in the SK models: systems with short orbital period have near zero eccentricity, because these binaries circularized during a mass-transfer episode; in contrast, longer orbital period systems have higher eccentricities.

The BH mass function also differs between WKs and SKs. At solar metallicity, the SK model has a strong peak at 8--10 M$_\odot$, whereas the WK model has a peak at 16-20 M$_\odot$. This difference is a consequence of the fact that in our WK models the natal kick anti-correlates with BH mass: more massive BHs form via direct collapse, hence with a fallback fraction $f_{\rm fb}=1$ corresponding to almost zero natal kick, whereas the low-mass BHs have a non negligible kick. In the SK models, the natal kick and the mass of the BH are unrelated by constructions, hence the resulting BH mass function is a combined effect of binary evolution (mass transfer) and of the initial mass function of the progenitor stars.

As previously discussed \citep{mapelli2026}, the WK models produce approximately 10--30 times more dormant BH binaries than the SK models. These features (i.e., the difference in number of systems, orbital periods, eccentricities, and BH masses) are common across all the considered binary evolution models (see Appendix~\ref{app:tables}, ~\ref{app:alpha}, \ref{app:qc}, and \ref{app:fa} for details).

\begin{figure*}
    \centering
    \includegraphics[width=\columnwidth]{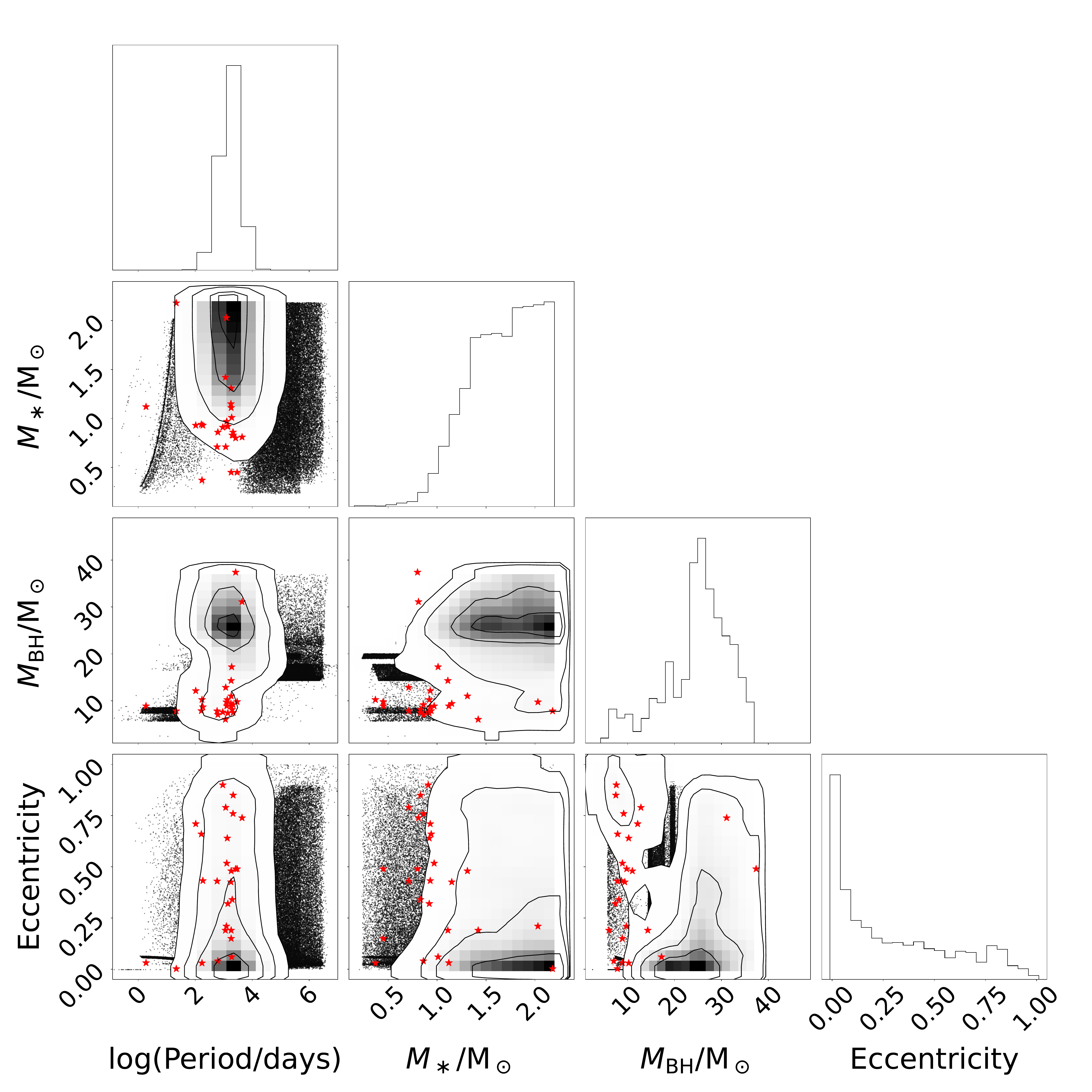}
    \includegraphics[width=\columnwidth]{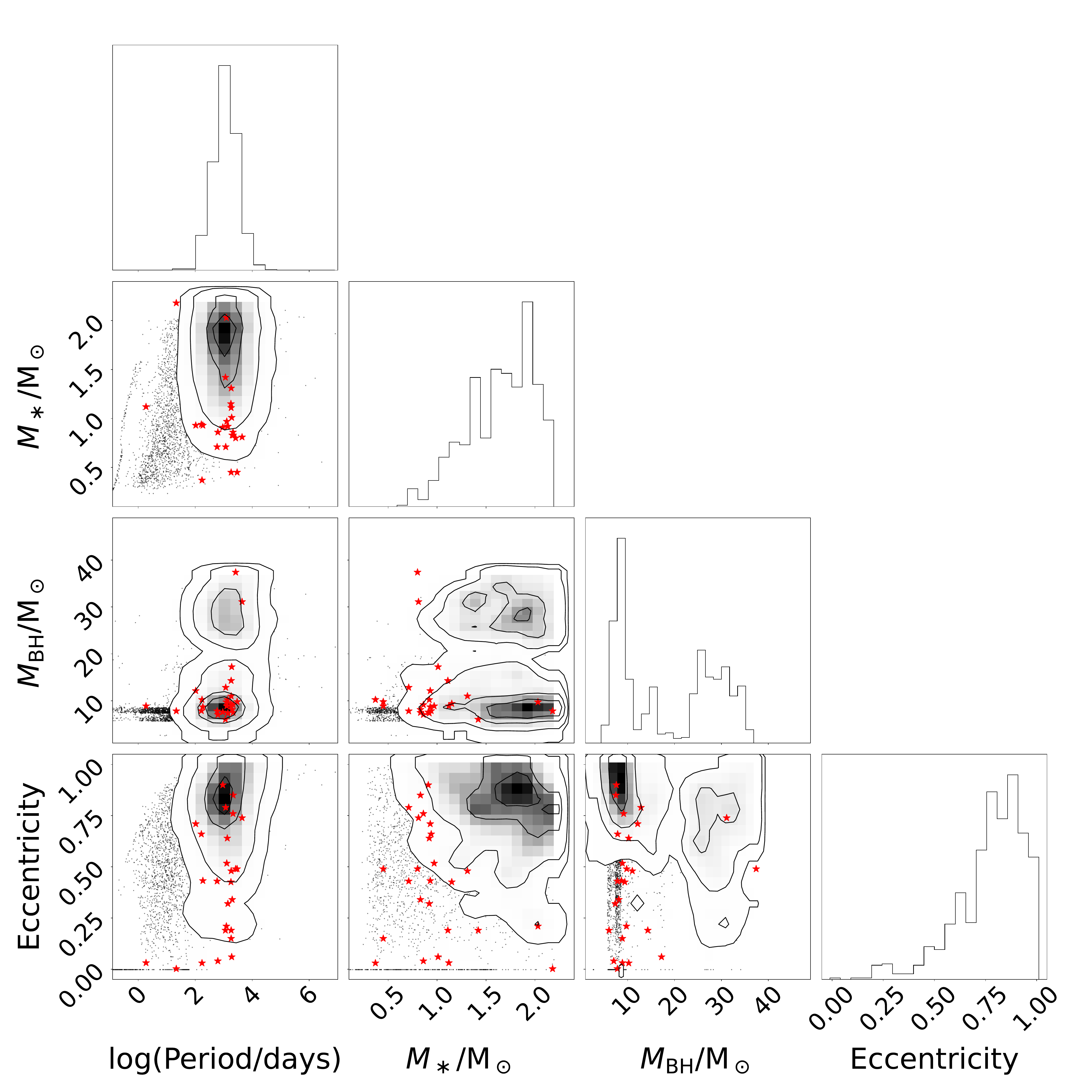}
    \caption{Same distributions as in  Fig.~\ref{fig:modA1o} (model A1), but weighted by visibility in \Gaia{} DR4. Left: WKs; right: SKs.}
    \label{fig:modA1}
\end{figure*}

Figure~\ref{fig:modA1} shows the same model as Fig.~\ref{fig:modA1o} but weighted by the probability of detecting each system in \Gaia{} DR4. The selection effects are particularly important for the orbital period and BH mass: systems with orbital periods ranging from $\sim{}100$ to a few $\times{}10^3$ days are more likely to be observed (because of the frequency and baseline of \Gaia{} observations, respectively) and more massive BHs are also easier to detect.

\subsection{Metallicity}\label{sec:met}

\begin{figure*}
    \centering
    \includegraphics[width=\columnwidth]{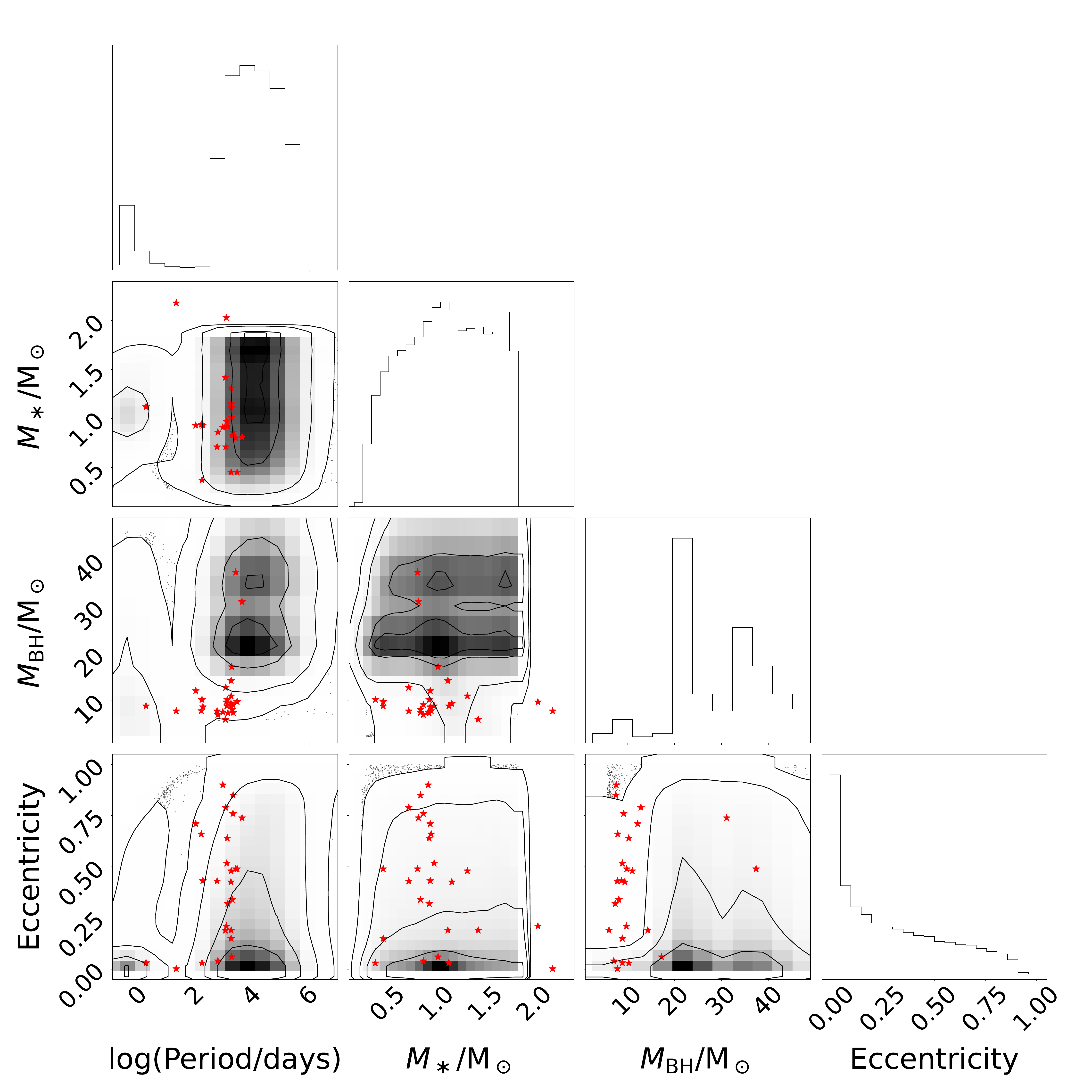}
    \includegraphics[width=\columnwidth]{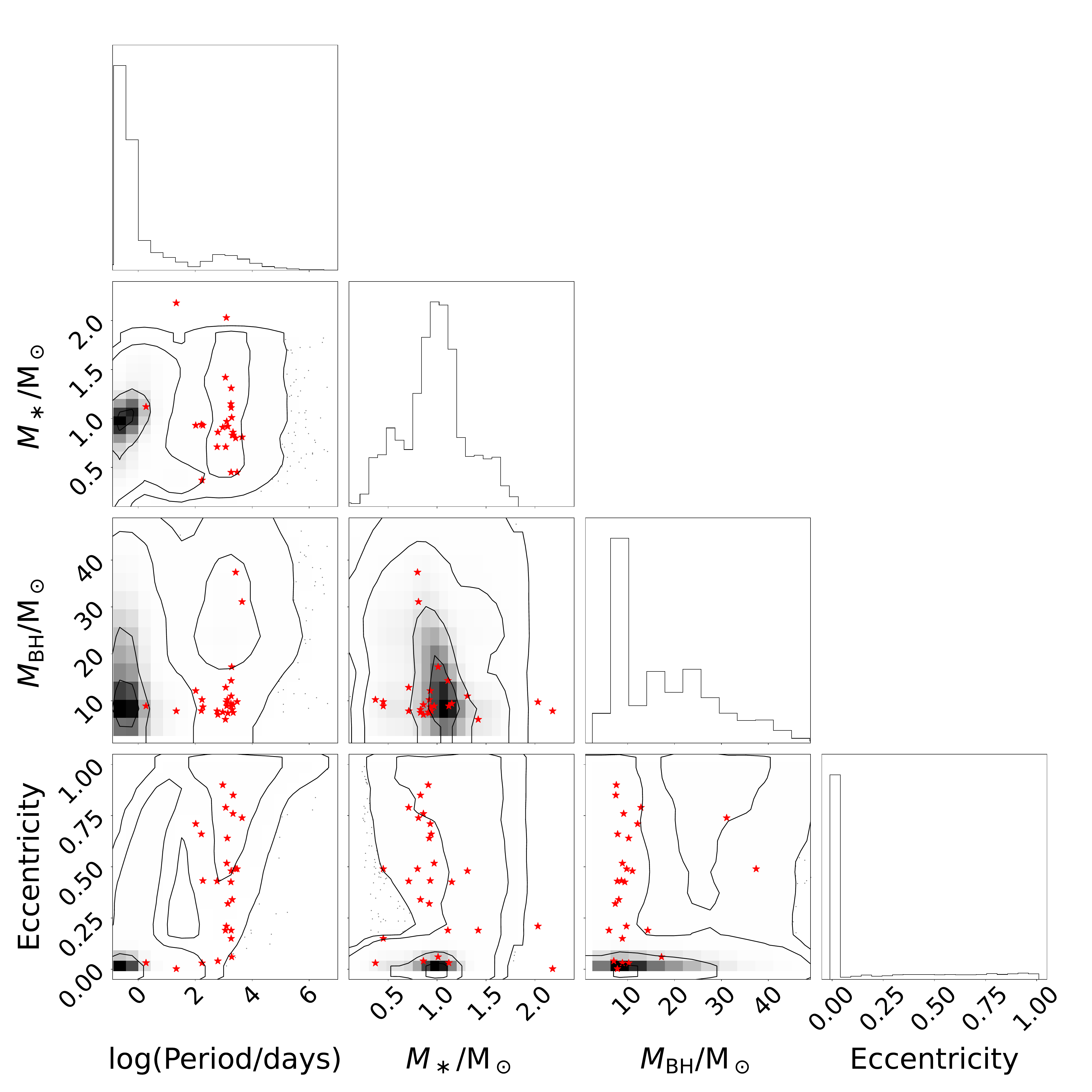}
    \caption{Same as Fig.~\ref{fig:modA1o} (intrinsic distributions of model A1), but for metallicity $Z=1.4\times{}10^{-4}$. Left: WKs; right: SKs.}
    \label{fig:modA1lowZo}
\end{figure*}

\begin{figure*}
    \centering
    \includegraphics[width=\columnwidth]{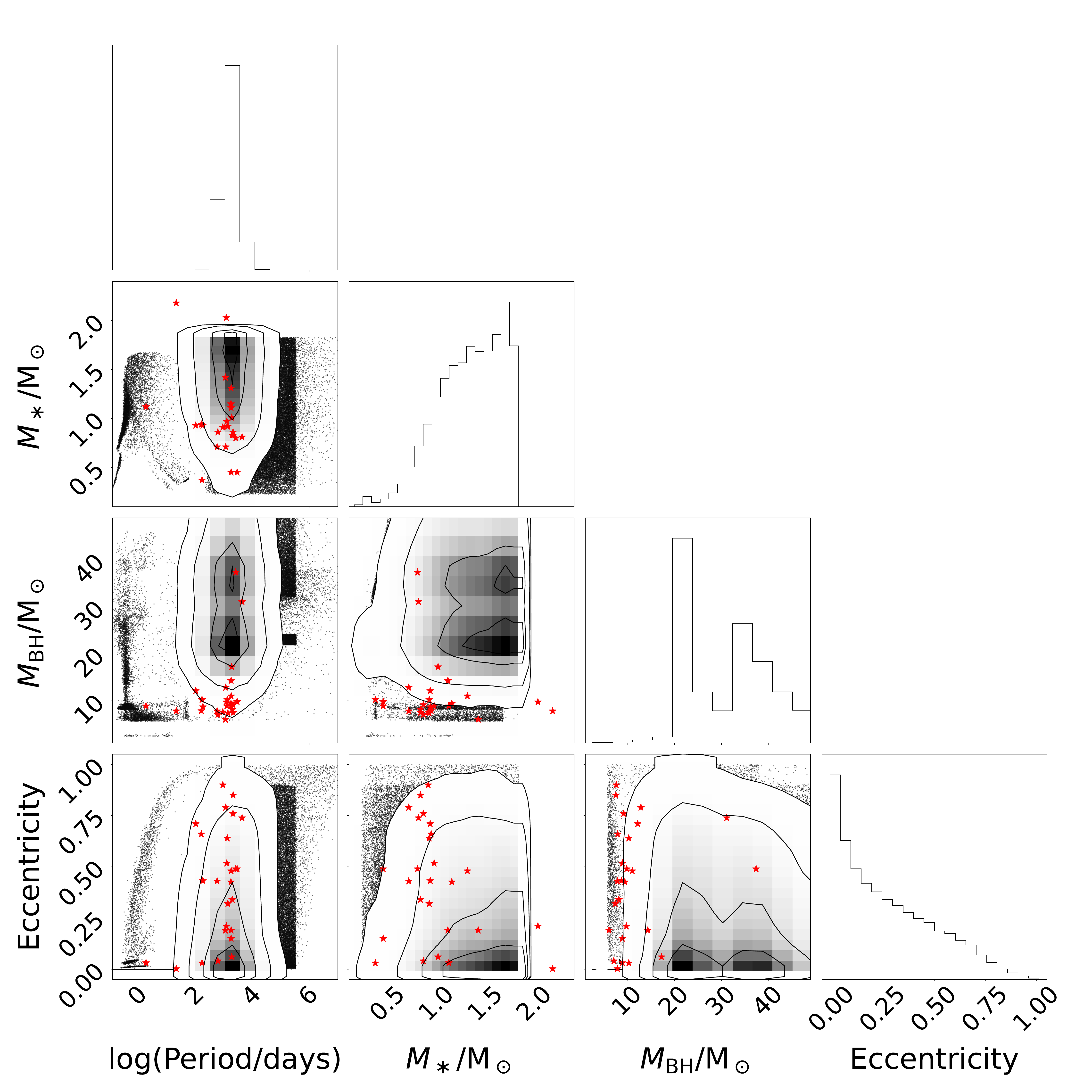}
    \includegraphics[width=\columnwidth]{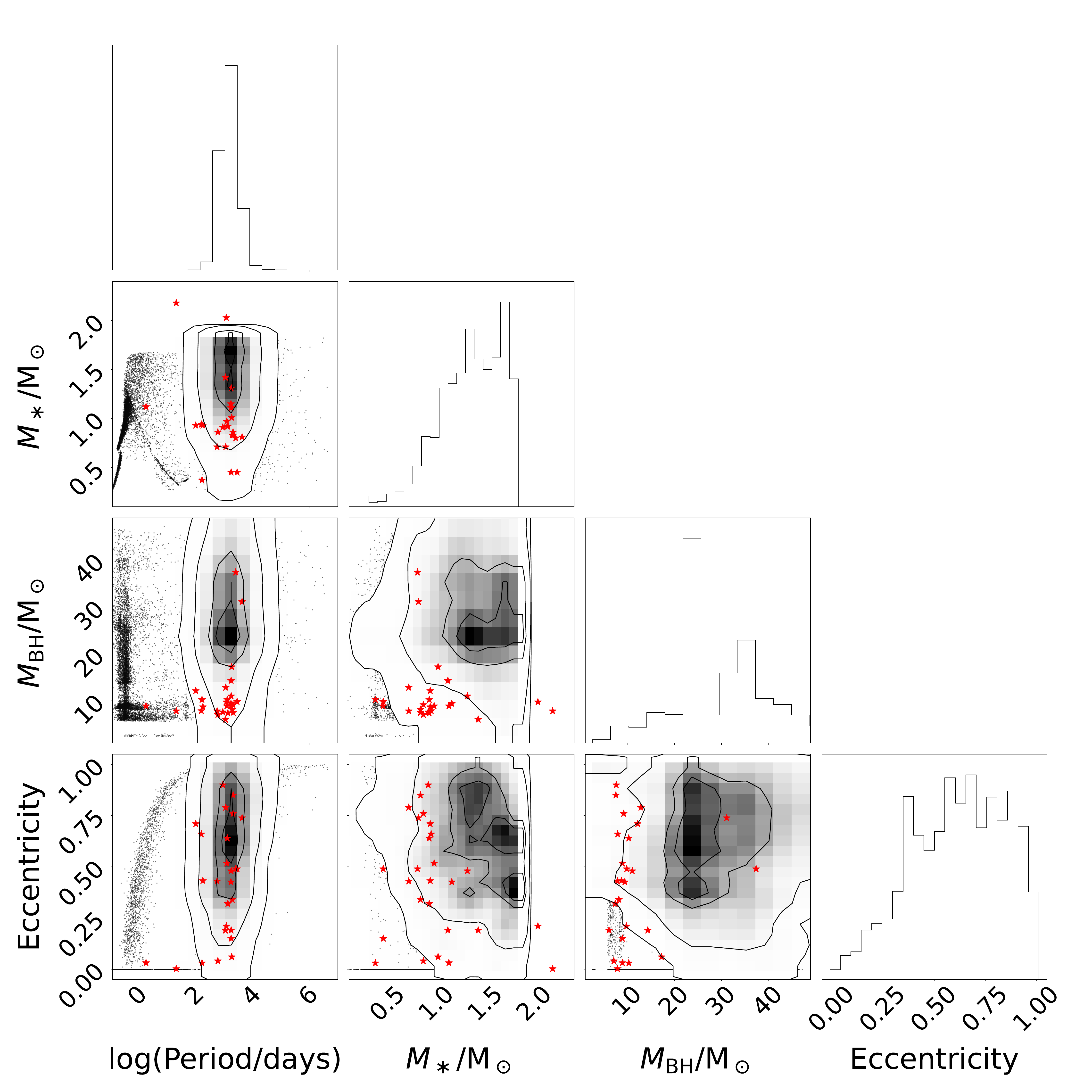}
    \caption{Same as Fig.~\ref{fig:modA1lowZo} (model A1 at metallicity $Z=1.4\times{}10^{-4}$) but weighted by visibility in \Gaia{} DR4. Left: WKs; right: SKs.}
    \label{fig:modA1lowZ}
\end{figure*}

Figures~\ref{fig:modA1lowZo} and \ref{fig:modA1lowZ} show again the results of model A1 but rerun with metallicity $Z=0.00014$ instead of solar metallicity ($Z=0.014$). Lower metallicity in our models (not only A1 but also the others) produces  larger maximum BH masses, up to $\sim{60}$ M$_\odot$, because stellar winds are weaker and allow the formation of more massive stellar cores \citep{woosley2002,mapelli2009,mapelli2010,belczynski2010}. This result depends on our assumptions about the explodability of massive stars and is largely determined by the  phenomenological model we adopt \citep{fryer2012}. We refer to the literature for a discussion of the related uncertainties \citep[e.g.,][]{sukhbold2016,ertl2020,burrows2021,schneider2021,schneider2023,maltsev2025}. Despite these uncertainties, the fact that the two \Gaia{} BHs with mass $m_{\rm BH}\sim{30-40}$ M$_\odot$ (BH3 and BH15) are also the ones with the lowest metallicity companions seem to qualitatively agree with this picture.

The intrinsic orbital period and eccentricity distribution of the low-metallicity SK model (Fig.~\ref{fig:modA1lowZo}) is also stretched toward shorter orbital periods and lower eccentricities than those of the corresponding SK model at high metallicity. This difference is also a result of stellar winds, as weaker stellar winds for BH progenitors imply both larger maximum stellar radii and larger stellar masses through the evolution. Thus, Roche-lobe overflow mass transfer is more common and leads to more effective orbital shrinking at low than at high metallicity. 

Note that the BHs with shorter orbital periods and lower eccentricities in the SK models at low metallicity are also the least massive ones, mostly in the 8--9 M$_\odot$ peak. If we consider the visibility-weighted distributions (Fig.~\ref{fig:modA1lowZ}), the 8--9 M$_\odot$ peak completely disappears even in the SK model, because the systems with the shortest orbital period are the most difficult to observe. This also explains why the visibility-weighted systems have much larger eccentricities than the intrinsic distribution in the models with SKs. 

The considerations of this Section also apply to the other models, with the caveat that larger values of the common-envelope parameter $\alpha{}$ lead to longer orbital separations of the surviving systems (Appendix~\ref{app:alpha})


\subsection{Metallicity-weighted Besan\c{c}on model}\label{sec:besancon}

\begin{figure*}
    \centering
    \includegraphics[width=\columnwidth]{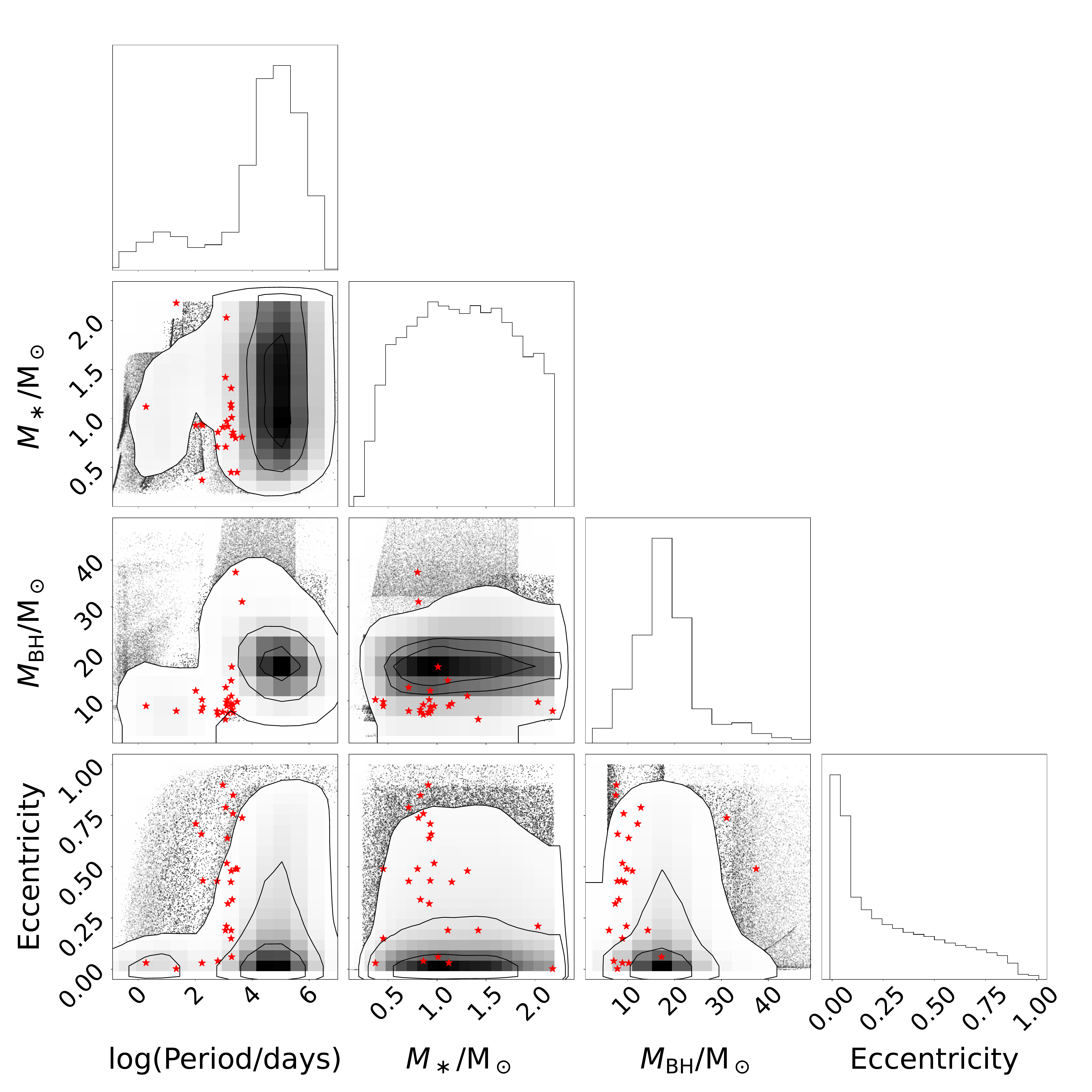}
    \includegraphics[width=\columnwidth]{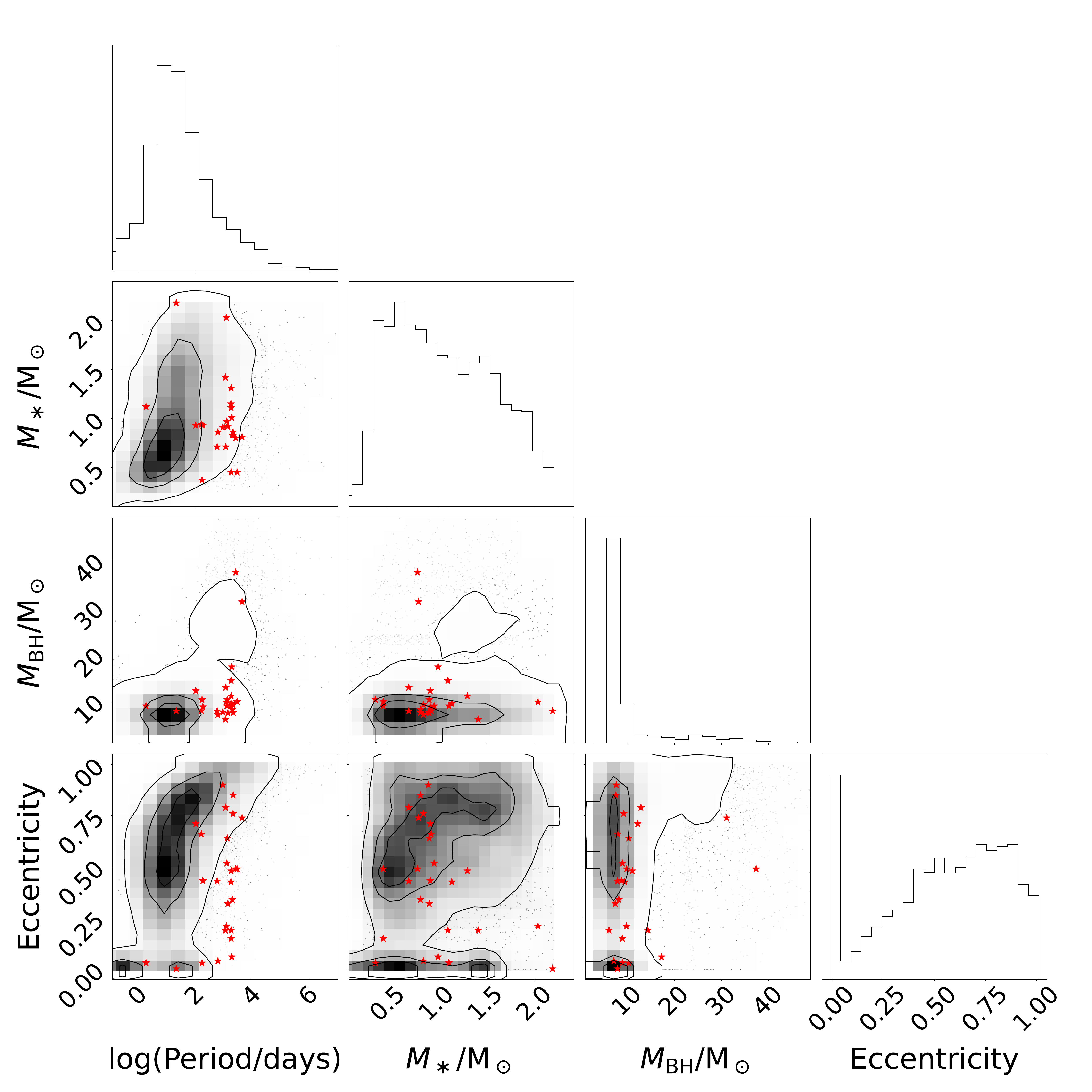}
    \caption{Same as Fig.~\ref{fig:modA1o} (intrinsic distributions of model A1), but for metallicities distributed according to the Besan\c{c}on model (see Section~\ref{sec:besancon}). Left: WKs; right: SKs.}
    \label{fig:modA1beso}
\end{figure*}

\begin{figure*}
    \centering
    \includegraphics[width=\columnwidth]{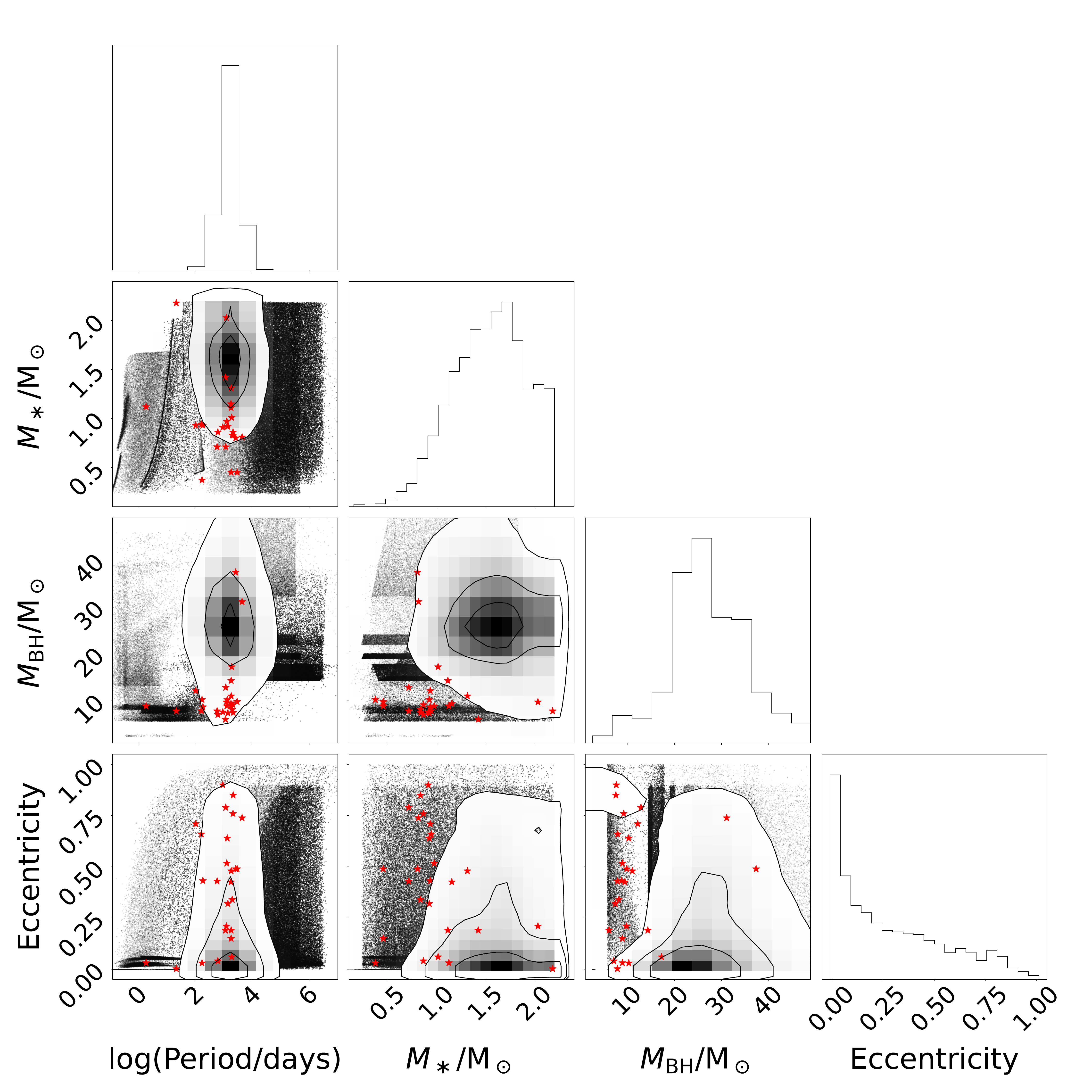}
    \includegraphics[width=\columnwidth]{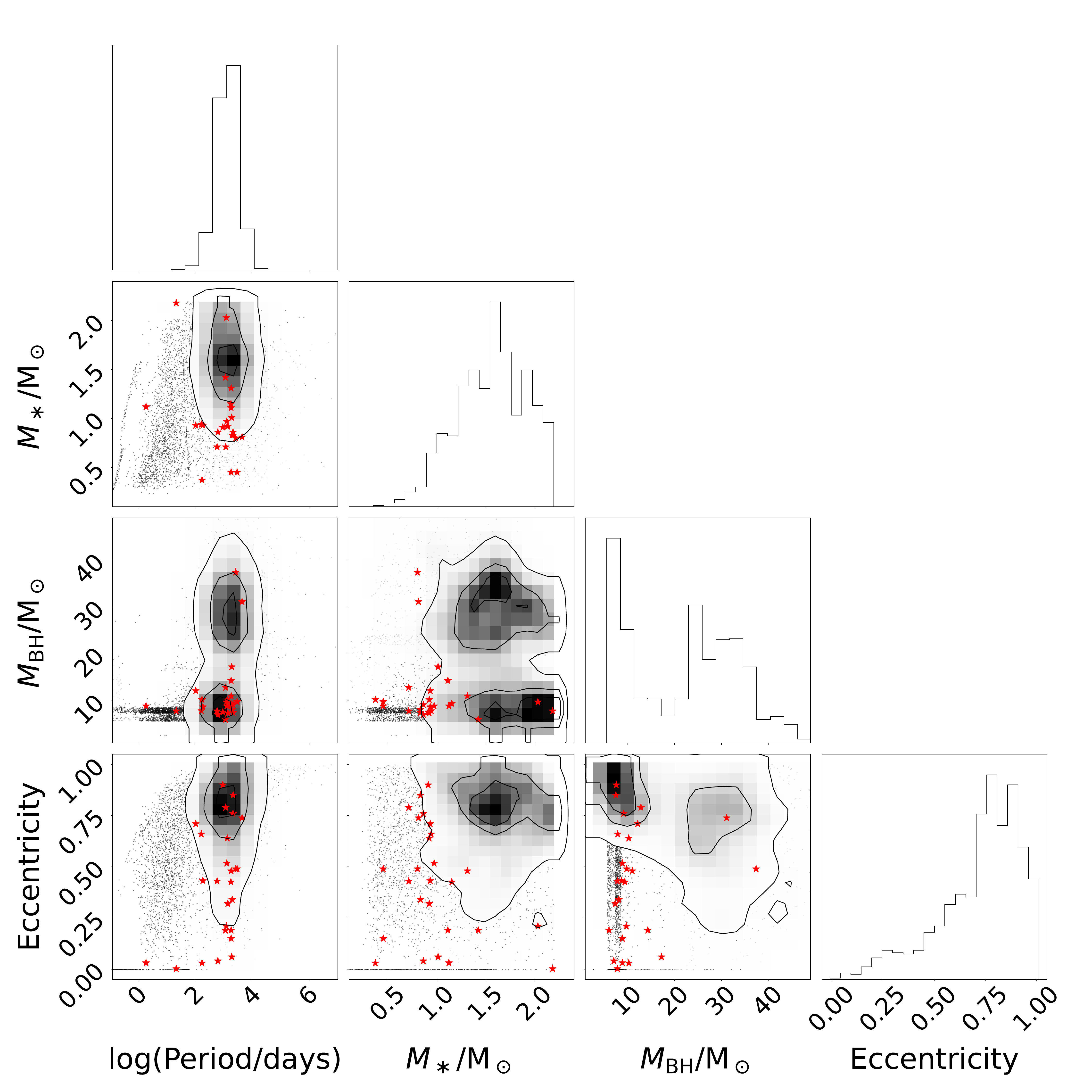}
    \caption{Same as Fig.~\ref{fig:modA1beso} (model A1  with metallicities distributed according to the Besan\c{c}on model) but weighted by visibility in \Gaia{} DR4. Left: WKs; right: SKs.}
    \label{fig:modA1bes}
\end{figure*}

In the previous Sections, we have considered models in which all the binary systems have the same metallicity for simplicity. Here, we show the results of a Besan\c{c}on model in which we also take into account the metallicity of the population. Since we have run populations with only two possible metallicities ($Z=1.4\times{}10^{-2}$ and $1.4\times{}10^{-4}$), we randomly assign the simulated models with $Z=1.4\times{}10^{-4}$ to the stellar particles of the Besan\c{c}on model with $[{\rm Fe/H}]<-0.48$ and the simulated models with $Z=1.4\times{}10^{-2}$ to the other particles. In a follow-up study, we will explore more metallicity values, but our previous work \citep[e.g.,][]{iorio2023} indicates that  models with $Z\leq{}10^{-3}$ yield similar results in terms of BH mass and formation efficiency. 

Figures~\ref{fig:modA1beso} and \ref{fig:modA1bes} show the result of this mixed metallicity model. The properties of the intrinsic and detectable populations are indeed intermediate between the metal-rich and metal-poor models that we have already discussed in the previous Sections. According to our Besan\c{c}on model, approximately $1/10$ of all the stars within a 3~kpc distance from the Sun have metallicity $[{\rm Fe/H}]\leq{}-0.48$. The percentage of \Gaia{} BH systems, however, strongly depends on the natal-kick models. We find that $\sim{13}$~\% of all BH binaries inside 3~kpc have metallicity  $[{\rm Fe/H}]\leq{}-0.48$ in the WK models, roughly consistent with the overall percentage of metal-poor stars, whereas $\sim{33}$\% of all BH binaries inside 3~kpc have metallicity  $[{\rm Fe/H}]\leq{}-0.48$ in the SK models. However, the probability of detecting metal-poor systems is quite different between WKs and SKs. As shown in Table~\ref{tab:model2}, $\sim{10-15}$\% of the metal-poor WK BHs are detectable compared to $\sim{1-5}$\% of the metal-poor SK BHs. For a qualitative comparison, in the \Gaia{} DR4 sample, 3 out of the 23 systems with a metallicity measurement (i.e., $\sim{13}$\%) have $[{\rm Fe/H}]\leq{}-0.48$.

\section{Discussion}\label{sec:discussion}
Here, we discuss the number of  detectable systems for each model and the mixing fractions between WK and SK models.

\subsection{Number of detections}\label{sec:num}

Our Besan\c{c}on model predicts a total stellar mass of $M_\ast(<3\,{}\textrm{kpc})\sim{10}^9$ M$_\odot$ inside a radius of 3~kpc from the Sun. This is approximately $1/3$ of the  total mass of our simulated binary population (when accounting for the low mass stars as well). We have also up-sampled our simulations by a factor of 10 for the \textsc{gaiamock} runs, i.e. we have run 10 different realizations for each binary system with different values of the distance from the Sun and the inclination. We thus define the number of detectable systems $N_{\rm det}$ in our models as the number of systems for which \textsc{gaiamock} gives a probability detection $p_{\rm det}>0.9$ divided by 30.  
Tables~\ref{tab:model1}, \ref{tab:model2}, and \ref{tab:model3} show the value of $N_{\rm det}$ we obtain for each of our models.

The number of expected detections in \Gaia{} DR4 provides support for a prevalence of BHs born with SKs. In particular, the models with SKs yield $N_{\rm det}$ between $\sim{20}$ and $\sim{160}$, whereas we would have expected between $\sim{480}$ and $\sim{2080}$ detections with \Gaia{} DR4 according to the models with WKs. Our calculations contain several approximations but the difference of at least one order of magnitude is striking and provides support for a scenario in which most BHs form with a non-negligible natal kick, at least if they are in a binary system. Among the SK models, those with a low value of $\alpha{}\lesssim{1}$ result in lower percentages of detectable BHs compared to the others, because they tend to produce systems with a shorter orbital period (Table~\ref{tab:model1}) -- too tight to detect with \Gaia{}. 

\subsection{Mixing fraction}\label{sec:fmix}

\begin{figure}
    \centering
    \includegraphics[width=\columnwidth]{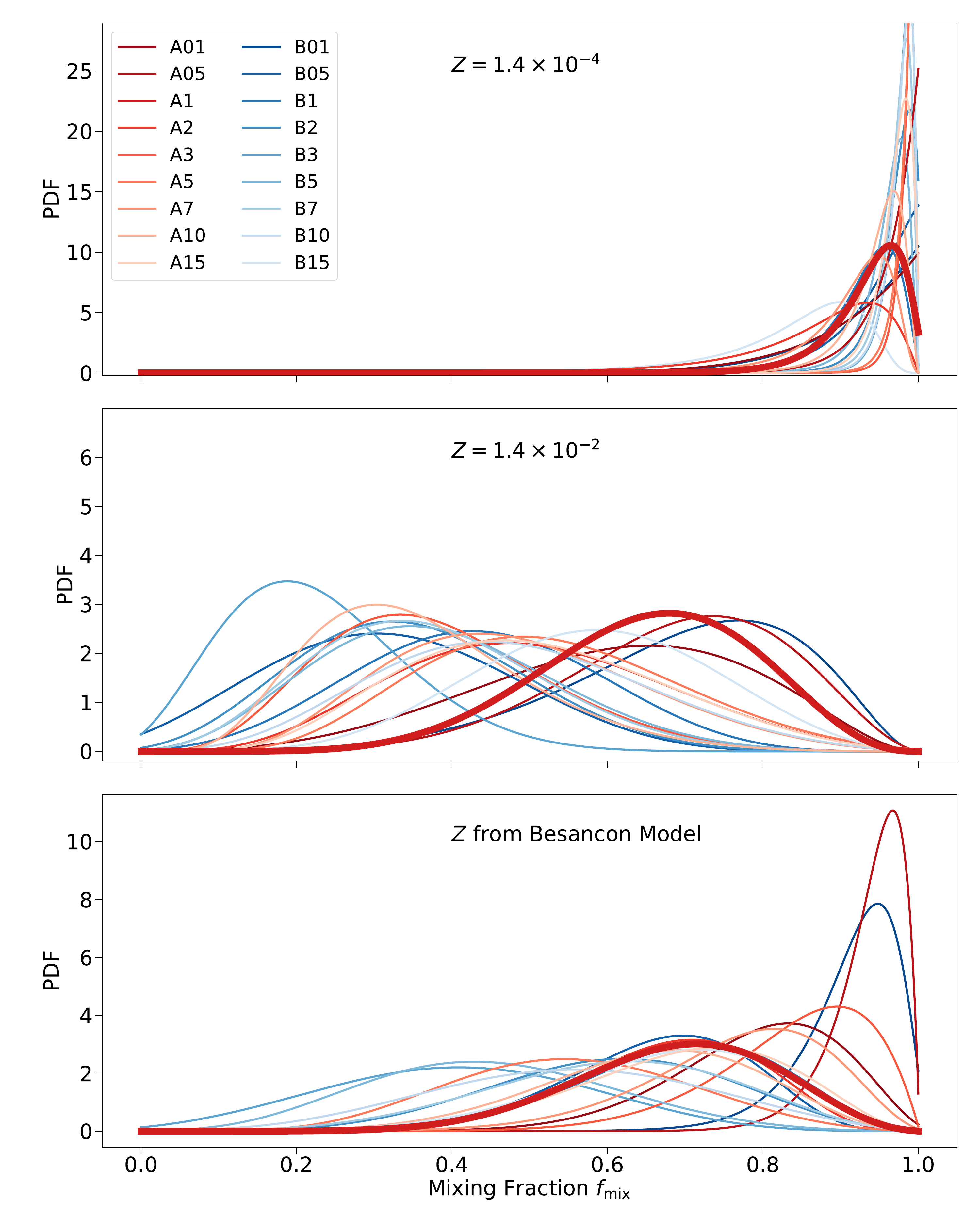}
    \caption{Posterior probability distribution functions (PDFs) of the mixing fraction ($f_{\rm mix}$) for all of our models. Upper plot: only the simulations with $Z=1.4\times{}10^{-4}$ are considered; central plot: only the simulations with $Z=0.014$ are considered; lower plot: we mix the metallicities according to the Besan\c{c}on model. The thick red line highlights model A1 (the same shown in Figures~\ref{fig:modA1o}--\ref{fig:modA1bes}). Tables~\ref{tab:model1}, \ref{tab:model2}, and \ref{tab:model3} report the median values of the upper, central, and lower plots, respectively. }
    \label{fig:mixf}
\end{figure}

Figure~\ref{fig:mixf} shows the mixing fractions for all models and for the three metallicity configurations. We have decided not to include the expected number of detections in the calculation of the mixing fractions; otherwise, we would have obtained values much more squeezed toward the SK models. Mixing fractions calculated without accounting for $N_{\rm det}$ are very sensitive to tiny details of the model, hence they span a large range of values across the considered models (see also the median values reported in Tables~\ref{tab:model1}, \ref{tab:model2}, and \ref{tab:model3}. This consideration  applies to both the simplified model in which we assume that all \Gaia{} BH progenitors have metallicity $Z=0.014$ (central plot of Fig.~\ref{fig:mixf}) and to the most realistic metallicity model (lower plot of Fig.~\ref{fig:mixf}) in which we distribute stellar metallicities according to the Besan\c{c}on model.

 In all the models,  the support for the SK models is mostly motivated by the observed peak    at $m_{\rm BH}\approx{}8-9$ M$_\odot$ and by the large fraction of high-eccentricity systems, whereas the support for the WK models comes from the requirement of matching the \Gaia{} DR4 BHs with large BH mass ($m_{\rm BH}\approx{}30-40$ M$_\odot$) and with 
 lower eccentricities.

The upper plot of Fig.~\ref{fig:mixf} shows a case in which only metal-poor progenitors are considered. This is of course not consistent with the \Gaia{} results because only $\sim{13}$\% of the \Gaia{} BHs are associated with metal-poor companions. However, we show this case to mention that at low metallicity the SK case seems to be able to explain almost all the \Gaia{} BHs alone (median $f_{\rm mix}$) because the BH mass function that we obtain with the low-$Z$ SK models is close to the observed one (with a primary peak at $m_{\rm BH}\approx{}8-9$ M$_\odot$ and a secondary peak at $\sim{}35$ M$_\odot$,  \citealt{shariat2026,vijaykumar2026}) and because the larger number of 
low-eccentricity systems (compared to the high-$Z$ case) is more consistent with the observations.



\section{Conclusions}
\label{sec:summary}

Gaia DR4 has delivered 26 dormant BH candidates with low-mass stellar companions \citep{gaiaDR4}. Here, we present a large set of new binary population-synthesis simulations investigating the formation of such systems. Specifically, we explore the impact of natal kicks, metallicity, mass-transfer stability criteria, common-envelope efficiency parameter $\alpha{}$,  accretion efficiency, and angular-momentum transport during mass transfer. We estimate the distribution of masses, eccentricities, and orbital periods of BH binaries, as well as the number of \Gaia{} DR4 detections for each model. 

Since natal kicks appear to be one of the most important parameters affecting both the detectability and the properties of the \Gaia{} BH populations, we also explore a mixing model combining our weak natal kick (WK) and strong natal kick (SK) models.
In the SK model, we draw the natal kicks of BHs from a lognormal distribution $\mathcal{N}(\mu{}, \sigma)$ function with mean
value $\mu{} = 5.60$ and standard deviation $\sigma{} = 0.68$, which is the current best-fit model to the natal kicks of young Galactic pulsars \citep{disberg2025}. In our WK model, we draw the BH natal kicks from the same distribution, but then we rescale them by the amount of fallback $(1-f_{\rm fb})$, where $f_{\rm fb}$ is the fraction of stellar mass that falls back on the proto-neutron star \citep{fryer2012}. Most models for BH natal kicks adopted in the recent population-synthesis literature are similar to our WK model, whereas the SK model is usually adopted for neutron stars but not for BHs.

Our main conclusions can be summarized as follows.


\begin{itemize}
\item[$\bullet$] Models with strong natal kicks (SKs) efficiently produce systems with high eccentricity; they also enforce a  correlation between eccentricity and orbital period, with zero-eccentricity systems having mostly $P<10$ days (systems that went through mass transfer and circularized) and high-eccentricity systems having mostly long-orbital periods. This correlation between eccentricity and orbital period is also observed in the \Gaia{} DR4 BHs \citep{gaiaDR4}.

\item[$\bullet$] The majority of the dormant BHs formed in the SK models have orbital period $\leq{}10^4$ days, whereas the bulk of the dormant BH population of the WK models has orbital period $P>10^4$ days. Hence, if WKs are common among BHs, \Gaia{} DR4 has only unveiled the tip of the iceberg of the long-orbital-period dormant BH population. 

\item[$\bullet$] The mass function of dormant BHs in the SK models has a sharp peak at $\sim{8-10}$ M$_\odot$, whereas it peaks at higher masses ($>15$ M$_\odot$) in the WK model, even if we start from the same phenomenological model.
This difference arises from the adopted kick models. In our WK model, the natal kick magnitude depends on the BH mass, with BHs born with mass $\geq{}15$ M$_\odot$ receiving almost no natal kicks. In contrast, our SK model is nearly independent of the BH mass. The mass functions of the observed \Gaia{} DR4 BHs also peaks at $\sim{8-10}$ M$_\odot$ \citep{gaiaDR4,shariat2026,vijaykumar2026}, as in our SK model.


\item[$\bullet$]At low metallicity, both the SK and the WK models produce a larger number of high-mass ($30-40$ M$_\odot$) BHs than at high metallicity. This happens because stellar winds are weaker at low metallicity allowing more stars to directly collapse into BHs. For a qualitative comparison, the two higher mass BHs reported by \Gaia{} DR4 (BH3 and BH15) also have the most metal-poor stellar companions of the sample.

\item[$\bullet$] The range of expected \Gaia{} DR4 detections is $N_{\rm det}\sim{}20-160$ for our SK models and $480-2080$ for our WK models.
Hence, our SK models predict a factor $10-20$ less detectable \Gaia{} BHs than the WK models.  The calculation of the detectable systems contains several approximations in our models and should be regarded as an order of magnitude estimate. However, this result suggest that a significant fraction of Galactic BHs is born with non-negligible natal kicks, as in our SK model.

\item[$\bullet$] We have calculated the mixing fractions $f_{\rm mix}$ between SK and WK systems with and without accounting for  the number of detections $N_{\rm det}$. If we account for $N_{\rm det}$, the mixing fractions are skewed in favor of the SK models. If we exclude $N_{\rm det}$ from the calculations, the mixing fraction is very sensitive to the metallicity and to the other binary evolution parameter. 

\item[$\bullet$] The other parameters that we explore (mass-transfer stability criteria, the common-envelope efficiency parameter $\alpha{}$, accretion efficiency, and angular-momentum transport during mass transfer) have an overall minor impact on the properties and number of dormant BHs compared to natal kicks. 

\end{itemize}

We conclude with two important caveats. Firstly, both our BH mass function and our natal kick models should be regarded as phenomenological models rather than theoretically robust expectations, given the uncertainties that affect both. 
Secondly, here we have neglected the dynamical formation channel. Including star cluster dynamics is important as it also leads to the formation of highly eccentric systems and more massive BHs (see, e.g., the companion paper by \citealt{marin2026b}). In future work, we will extend our analysis to dynamically formed systems. Keeping these caveats in mind, our results show that \Gaia{} DR4 systems  provide constraints on the formation channels of BHs, complementary to gravitational-wave data. Specifically, the estimated number of detections and the \Gaia{} BH mass function suggest a preference for high natal kicks, 
similar to the ones inferred from Galactic pulsars. 
If, instead, most BHs form with weak natal kicks, we predict that the population delivered by \Gaia{} DR4 is only the tip of the iceberg of a much more abundant population of dormant BHs with even longer orbital separations.


\section*{Data availability}
\textsc{sevn} \citep{iorio2023} is available via GitLab following \href{https://gitlab.com/sevncodes/sevn}{this link}. Here, we have used version 
V2.18 (commit 307cd279). 
The main simulation outputs used in this paper and several additional figures will be available in Zenodo after publication. 

\begin{acknowledgements}

We acknowledge support from the Deutsche Forschungsgemeinschaft (DFG, German Research Foundation) through project number 546850815 (acronym: DoBlack; PI: M.~Mapelli) and under Germany's Excellence Strategy EXC 2181/1 - 390900948 (the Heidelberg STRUCTURES Excellence Cluster). 
MM acknowledges support from the European Research Council for the ERC Advanced grant IMBLACK, under contract no. 101197608. 
SR acknowledges support from the Deut\-sche For\-schungs\-ge\-mein\-schaft (DFG, German Research Foundation) – project number 546677095. 
CS and LdS acknowledge financial support from the Alexander von Humboldt Foundation for the Humboldt Research Fellowship. 
GI is supported by a fellowship grant from la Caixa Foundation (ID 100010434, code LCF/BQ/PI24/12040020). 
The simulations were performed thanks to the support of the state of Baden-W\"urttemberg through bwHPC and the DFG through grants INST 35/1597-1 FUGG and INST 35/1503-1 FUGG. 
This research made use of \textsc{NumPy} \citep{Harris20}, \textsc{SciPy} \citep{SciPy2020}, \textsc{Pandas} \citep{Pandas2024}. Plots were produced using \textsc{Matplotlib} \citep{Hunter2007}.

\end{acknowledgements}

\bibliographystyle{aa} 
\bibliography{bibliography}

\begin{appendix}

\section{Summarizing tables}\label{app:tables} 
In this Section, we present the main tables describing all our models, the estimated number of detections ($N_{\rm det}$, calculated as described in Sect.~\ref{sec:num}) in \Gaia{} DR4, the detectability fraction ($f_{\rm det}$), and the mixing fractions between WKs and SKs (calculated as described in Sect.~\ref{sec:calc_fmix}). The detectability fraction $f_{\rm det}$ is defined as the number of detectable systems divided by the total number of simulated systems. We find values of $f_{\rm det}\sim{0.01-0.1}$ across most models. In the WK models, most undetectable systems are invisible because they have orbital periods that are too long, whereas in the SK models undetectable systems are mostly invisible for the opposite reason (i.e., their orbital periods are too short).


\begin{table*}[htbp] 

\caption{{Summary of the models at $Z=0.014$, the expected number of detections, and their median mixing fractions $f_{\rm kick}$ with their 68\% credible interval. Each model was run twice, the first time by sampling the natal kicks from the lognormal distribution by \citet[][]{disberg2025} (strong kicks, SK) and the second time by sampling the natal kicks from the same distribution and then reducing them by the amount of fallback (weak kicks, WK, see Section~\ref{sec:kicks} for details). The mixing fractions $f_{\rm kick}$ are the fractions between models SK and WK inferred from our Bayesian framework. In our definition, all \Gaia{} BHs receive strong kicks (SK) if $f_{\rm kick}=1$.  }}
\begin{center}
    \renewcommand{\arraystretch}{1.2}
    \begin{tabular}{ccc ccc ccc c}
    \hline   
  Model  & $q_{\rm c}$ & $\alpha$  & $f_{\rm a}$ & Ang. Mom.  & $N_{\rm det}$ WK & $N_{\rm det}$ SK & $f_{\rm det}$ WK & $f_{\rm det}$ SK & $f_{\rm kick}$ \\ 
    \hline

A01   & H02 & 0.1 & 0.5 & Isot.  & 489 & 21 & 0.03 & 0.03 & $0.62_{-0.19}^{+0.17}$ \\
A05   & H02 & 0.5 & 0.5 & Isot.  & 498 & 24 & 0.02 & 0.02 & $0.7_{-0.16}^{+0.13}$ \\ 
A1   & H02 & 1.0 & 0.5 & Isot.  & 541 & 30 & 0.03 & 0.04 & $0.66_{-0.15}^{+0.13}$ \\ 
A2   & H02 & 2.0 & 0.5 & Isot.  & 610 & 42 & 0.03 & 0.07 & $0.5_{-0.17}^{+0.19}$ \\ 
A3   & H02 & 3.0 & 0.5 & Isot.  & 656 & 36 & 0.03 & 0.08 & $0.37_{-0.13}^{+0.16}$ \\ 
A5   & H02 & 5.0 & 0.5 & Isot.  & 722 & 38 & 0.04 & 0.11 & $0.52_{-0.16}^{+0.18}$ \\ 
A7   & H02 & 7.0 & 0.5 & Isot.  & 800 & 41 & 0.04 & 0.16 & $0.47_{-0.15}^{+0.18}$ \\ 
A10   & H02 & 10.0 & 0.5 & Isot. & 878 & 35 & 0.05 & 0.17 & $0.34_{-0.12}^{+0.16}$ \\ 
A15   & H02 & 15.0 & 0.5 & Isot. & 1023 & 31 & 0.05 & 0.19 & $0.5_{-0.16}^{+0.18}$ \\ 
B01   & I23 & 0.1 & 0.5 & Isot.  & 487 & 24 & 0.02 & 0.01 & $0.72_{-0.18}^{+0.13}$ \\ 
B05   & I23 & 0.5 & 0.5 & Isot.  & 525 & 53 & 0.02 & 0.01 & $0.32_{-0.16}^{+0.17}$ \\ 
B1   & I23 & 1.0 & 0.5 & Isot.  & 604 & 68 & 0.02 & 0.03 & $0.43_{-0.16}^{+0.16}$ \\ 
B2   & I23 & 2.0 & 0.5 & Isot.  & 799 & 86 & 0.03 & 0.05 & $0.34_{-0.14}^{+0.16}$ \\ 
B3   & I23 & 3.0 & 0.5 & Isot.  & 952 & 96 & 0.04 & 0.06 & $0.21_{-0.1}^{+0.13}$ \\ 
B5   & I23 & 5.0 & 0.5 & Isot.  & 1159 & 95 & 0.05 & 0.08 & $0.37_{-0.14}^{+0.17}$ \\ 
B7   & I23 & 7.0 & 0.5 & Isot.  & 1313 & 96 & 0.06 & 0.09 & $0.36_{-0.14}^{+0.16}$ \\ 
B10   & I23 & 10.0 & 0.5 & Isot. & 1510 & 90 & 0.06 & 0.1 & $0.47_{-0.17}^{+0.18}$ \\ 
B15   & I23 & 15.0 & 0.5 & Isot. & 1717 & 89 & 0.07 & 0.12 & $0.58_{-0.16}^{+0.16}$ \\ 
AJ01   & H02 & 0.1 & 0.0 & Jeans  & 484 & 20 & 0.03 & 0.02 & $0.76_{-0.15}^{+0.11}$ \\ 
AJ05   & H02 & 0.5 & 0.0 & Jeans  & 499 & 27 & 0.03 & 0.03 & $0.63_{-0.17}^{+0.15}$ \\ 
AJ1   & H02 & 1.0 & 0.0 & Jeans  & 539 & 28 & 0.03 & 0.03 & $0.53_{-0.19}^{+0.19}$ \\ 
AJ2   & H02 & 2.0 & 0.0 & Jeans  & 612 & 35 & 0.03 & 0.06 & $0.42_{-0.15}^{+0.17}$ \\ 
AJ3   & H02 & 3.0 & 0.0 & Jeans  & 663 & 35 & 0.03 & 0.08 & $0.64_{-0.16}^{+0.15}$ \\ 
AJ5   & H02 & 5.0 & 0.0 & Jeans  & 730 & 37 & 0.04 & 0.12 & $0.59_{-0.17}^{+0.17}$ \\ 
AJ7   & H02 & 7.0 & 0.0 & Jeans  & 810 & 38 & 0.04 & 0.15 & $0.49_{-0.17}^{+0.2}$ \\ 
AJ10   & H02 & 10.0 & 0.0 & Jeans & 868 & 35 & 0.04 & 0.17 & $0.49_{-0.16}^{+0.2}$ \\ 
AJ15   & H02 & 15.0 & 0.0 & Jeans & 1013 & 30 & 0.05 & 0.19 & $0.43_{-0.14}^{+0.16}$ \\ 
BJ01   & I23 & 0.1 & 0.0 & Jeans & 490 & 30 & 0.02 & 0.01 & $0.64_{-0.19}^{+0.14}$ \\ 
BJ05   & I23 & 0.5 & 0.0 & Jeans  & 531 & 68 & 0.02 & 0.01 & $0.4_{-0.18}^{+0.18}$ \\ 
BJ1   & I23 & 1.0 & 0.0 & Jeans  & 645 & 90 & 0.02 & 0.02 & $0.25_{-0.15}^{+0.18}$ \\ 
BJ2   & I23 & 2.0 & 0.0 & Jeans  & 862 & 119 & 0.03 & 0.03 & $0.15_{-0.1}^{+0.13}$ \\ 
BJ3   & I23 & 3.0 & 0.0 & Jeans  & 1044 & 139 & 0.03 & 0.04 & $0.12_{-0.08}^{+0.11}$ \\ 
BJ5   & I23 & 5.0 & 0.0 & Jeans  & 1272 & 151 & 0.04 & 0.05 & $0.15_{-0.09}^{+0.12}$ \\ 
BJ7   & I23 & 7.0 & 0.0 & Jeans  & 1469 & 145 & 0.05 & 0.06 & $0.27_{-0.11}^{+0.13}$ \\ 
BJ10   & I23 & 10.0 & 0.0 & Jeans  & 1654 & 153 & 0.06 & 0.07 & $0.25_{-0.12}^{+0.15}$ \\ 
BJ15   & I23 & 15.0 & 0.0 & Jeans  & 1926 & 156 & 0.06 & 0.07 & $0.37_{-0.14}^{+0.15}$ \\ 
\hline 

    \end{tabular}
\renewcommand{\arraystretch}{1.0}
   \label{tab:model1}
   \end{center}
    \vspace{0.1cm}\footnotesize{Column 1: model name (models with name starting with A differ from models starting with B only for the choice of the critical mass ratios $q_{\rm c}$; the number in the name indicates the value of $\alpha{}$; when the name includes a J it assumes the Jeans model for angular momentum loss otherwise the isotropic re-emission); column 2: H02 and I23 refer to the choice of $q_{\rm c}$ (see Table~\ref{tab:qc}); column 3: value of the common-envelope $\alpha{}$ parameter; column 4: accretion efficiency ($f_{\rm a}$); column 5: angular momentum transport mode (isotropic re-emission or Jeans mode); column 6: number of expected detections in the WK case ($N_{\rm det}$ WK); column 7: number of expected detections in the SK case ($N_{\rm det}$ SK); column 8: fraction of detectable dormant systems (over all the simulated systems) in the WK models column; column 9: fraction of detectable dormant systems (over all the simulated systems) in the SK models column; 10: mixing fraction between the simulations in which we assume no modulation of the kicks by fallback (strong kicks, SK) and those in which the kicks are modulated by fallback (weak kicks, WK). The values reported here are the median and the 68\% credible interval of the posterior distributions. }
\end{table*}


\begin{table*}[htbp] 
  \caption{{Same as Table~\ref{tab:model1} but for metallicity  $Z=0.00014$. Note that the values of $N_{\rm det}$ in this Table do not represent a realistic configuration, because we are assuming that all stars in the Solar neighborhood are metal poor. The purpose of this Table is to illustrate what happens to the most relevant quantities in a metal-poor environment.}}
  \begin{center}
    \renewcommand{\arraystretch}{1.2}
    \begin{tabular}{ccc ccc ccc c}
    \hline   
  Model  & $q_{\rm c}$ & $\alpha$  & $f_{\rm a}$ & Ang. Mom.  & $N_{\rm det}$ WK & $N_{\rm det}$ SK  & $f_{\rm det}$ WK & $f_{\rm det}$ SK & $f_{\rm kick}$ \\ 

    \hline
A01   & H02 & 0.1 & 0.5 & Isot.  & 3281 & 99 & 0.16 & 0.23 & $0.93_{-0.1}^{+0.05}$ \\
A05   & H02 & 0.5 & 0.5 & Isot.  & 3285 & 104 & 0.16 & 0.08 & $0.97_{-0.04}^{+0.02}$ \\
A1   & H02 & 1.0 & 0.5 & Isot.  & 3278 & 108 & 0.15 & 0.04 & $0.94_{-0.05}^{+0.03}$ \\
A2   & H02 & 2.0 & 0.5 & Isot.  & 3285 & 105 & 0.13 & 0.02 & $0.89_{-0.11}^{+0.06}$ \\
A3   & H02 & 3.0 & 0.5 & Isot.  & 3279 & 99 & 0.12 & 0.01 & $0.99_{-0.01}^{+0.01}$ \\
A5   & H02 & 5.0 & 0.5 & Isot.  & 3286 & 107 & 0.1 & 0.01 & $0.99_{-0.02}^{+0.01}$ \\
A7   & H02 & 7.0 & 0.5 & Isot.  & 3310 & 113 & 0.1 & 0.01 & $0.93_{-0.07}^{+0.04}$ \\
A10   & H02 & 10.0 & 0.5 & Isot. & 3302 & 122 & 0.09 & 0.01 & $0.95_{-0.04}^{+0.02}$ \\
A15   & H02 & 15.0 & 0.5 & Isot. & 3308 & 139 & 0.08 & 0.01 & $0.97_{-0.03}^{+0.02}$ \\
B01   & I23 & 0.1 & 0.5 & Isot.  & 3290 & 96 & 0.16 & 0.23 & $0.94_{-0.09}^{+0.05}$ \\
B05   & I23 & 0.5 & 0.5 & Isot.  & 3280 & 103 & 0.16 & 0.08 & $0.96_{-0.06}^{+0.03}$ \\
B1   & I23 & 1.0 & 0.5 & Isot.  & 3268 & 110 & 0.14 & 0.04 & $0.94_{-0.05}^{+0.03}$ \\
B2   & I23 & 2.0 & 0.5 & Isot.  & 3280 & 103 & 0.13 & 0.02 & $0.98_{-0.03}^{+0.02}$ \\
B3   & I23 & 3.0 & 0.5 & Isot.  & 3262 & 108 & 0.11 & 0.01 & $0.98_{-0.02}^{+0.01}$ \\
B5   & I23 & 5.0 & 0.5 & Isot.  & 3291 & 120 & 0.1 & 0.01 & $0.97_{-0.03}^{+0.02}$ \\
B7   & I23 & 7.0 & 0.5 & Isot.  & 3310 & 118 & 0.1 & 0.01 & $0.98_{-0.02}^{+0.01}$ \\
B10   & I23 & 10.0 & 0.5 & Isot. & 3316 & 134 & 0.09 & 0.01 & $0.98_{-0.02}^{+0.01}$ \\
B15   & I23 & 15.0 & 0.5 & Isot. & 3330 & 133 & 0.08 & 0.01 & $0.86_{-0.11}^{+0.06}$ \\
AJ01   & H02 & 0.1 & 0.0 & Jeans  & 3272 & 100 & 0.16 & 0.22 & $0.94_{-0.09}^{+0.04}$ \\
AJ05   & H02 & 0.5 & 0.0 & Jeans  & 3269 & 99 & 0.15 & 0.07 & $0.93_{-0.07}^{+0.05}$ \\
AJ1   & H02 & 1.0 & 0.0 & Jeans  & 3279 & 102 & 0.15 & 0.04 & $0.94_{-0.05}^{+0.03}$ \\
AJ2   & H02 & 2.0 & 0.0 & Jeans  & 3288 & 111 & 0.13 & 0.03 & $0.97_{-0.03}^{+0.02}$ \\
AJ3   & H02 & 3.0 & 0.0 & Jeans  & 3296 & 115 & 0.12 & 0.02 & $0.95_{-0.05}^{+0.03}$ \\
AJ5   & H02 & 5.0 & 0.0 & Jeans  & 3283 & 113 & 0.11 & 0.01 & $0.97_{-0.03}^{+0.02}$ \\
AJ7   & H02 & 7.0 & 0.0 & Jeans  & 3268 & 116 & 0.1 & 0.01 & $0.89_{-0.09}^{+0.05}$ \\
AJ10   & H02 & 10.0 & 0.0 & Jeans & 3310 & 120 & 0.09 & 0.01 & $0.97_{-0.03}^{+0.02}$ \\
AJ15   & H02 & 15.0 & 0.0 & Jeans & 3292 & 136 & 0.09 & 0.01 & $0.93_{-0.06}^{+0.03}$ \\
BJ01   & I23 & 0.1 & 0.0 & Jeans & 3282 & 105 & 0.16 & 0.23 & $0.94_{-0.09}^{+0.05}$ \\
BJ05   & I23 & 0.5 & 0.0 & Jeans  & 3281 & 97 & 0.15 & 0.07 & $0.95_{-0.06}^{+0.03}$ \\
BJ1   & I23 & 1.0 & 0.0 & Jeans  & 3278 & 102 & 0.15 & 0.04 & $0.96_{-0.05}^{+0.02}$ \\
BJ2   & I23 & 2.0 & 0.0 & Jeans  & 3285 & 105 & 0.13 & 0.03 & $0.95_{-0.05}^{+0.03}$ \\
BJ3   & I23 & 3.0 & 0.0 & Jeans  & 3297 & 101 & 0.12 & 0.02 & $0.94_{-0.04}^{+0.03}$ \\
BJ5   & I23 & 5.0 & 0.0 & Jeans  & 3287 & 115 & 0.11 & 0.01 & $0.97_{-0.03}^{+0.02}$ \\
BJ7   & I23 & 7.0 & 0.0 & Jeans  & 3288 & 115 & 0.1 & 0.01 & $0.96_{-0.04}^{+0.02}$ \\
BJ10   & I23 & 10.0 & 0.0 & Jeans  & 3312 & 123 & 0.09 & 0.01 & $0.99_{-0.01}^{+0.01}$ \\

\hline 

    \end{tabular}
    \end{center}
\renewcommand{\arraystretch}{1.0}
   \label{tab:model2}
\end{table*}


\begin{table*}[htbp] 
\begin{center}
\caption{{Same as Table~\ref{tab:model1} but for a model in which stellar metallicities are distributed according to our Besan\c{c}on model.  }}
    \renewcommand{\arraystretch}{1.2}
    \begin{tabular}{ccc cc ccccc}
    \hline   
  Model  & $q_{\rm c}$ & $\alpha$  & $f_{\rm a}$ & Ang. Mom.  & $N_{\rm det}$ WK & $N_{\rm det}$ SK  & $f_{\rm det}$ WK & $f_{\rm det}$ SK & $f_{\rm kick}$ \\ 
    \hline


\hline 

A01   & H02 & 0.1 & 0.5 & Isot.  & 787 & 28 & 0.04 & 0.04 & $0.8_{-0.12}^{+0.1}$ \\ 
A05   & H02 & 0.5 & 0.5 & Isot.  & 790 & 36 & 0.04 & 0.01 & $0.95_{-0.05}^{+0.03}$ \\ 
A1   & H02 & 1.0 & 0.5 & Isot.  & 835 & 38 & 0.04 & 0.05 & $0.69_{-0.14}^{+0.12}$ \\ 
A2   & H02 & 2.0 & 0.5 & Isot.  & 890 & 51 & 0.04 & 0.02 & $0.68_{-0.14}^{+0.12}$ \\ 
A3   & H02 & 3.0 & 0.5 & Isot.  & 921 & 43 & 0.05 & 0.04 & $0.85_{-0.12}^{+0.08}$ \\ 
A5   & H02 & 5.0 & 0.5 & Isot.  & 990 & 45 & 0.05 & 0.1 & $0.55_{-0.15}^{+0.16}$ \\ 
A7   & H02 & 7.0 & 0.5 & Isot.  & 1062 & 49 & 0.05 & 0.03 & $0.78_{-0.13}^{+0.1}$ \\ 
A10   & H02 & 10.0 & 0.5 & Isot. & 1133 & 43 & 0.05 & 0.04 & $0.66_{-0.15}^{+0.13}$ \\ 
A15   & H02 & 15.0 & 0.5 & Isot. & 1267 & 39 & 0.07 & 0.05 & $0.71_{-0.15}^{+0.12}$ \\ 
B01   & I23 & 0.1 & 0.5 & Isot.  & 776 & 33 & 0.04 & 0.01 & $0.92_{-0.07}^{+0.04}$ \\ 
B05   & I23 & 0.5 & 0.5 & Isot.  & 801 & 56 & 0.03 & 0.02 & $0.67_{-0.13}^{+0.11}$ \\ 
B1   & I23 & 1.0 & 0.5 & Isot.  & 884 & 75 & 0.04 & 0.03 & $0.7_{-0.14}^{+0.12}$ \\ 
B2   & I23 & 2.0 & 0.5 & Isot.  & 1050 & 86 & 0.04 & 0.05 & $0.61_{-0.16}^{+0.15}$ \\ 
B3   & I23 & 3.0 & 0.5 & Isot.  & 1197 & 99 & 0.05 & 0.04 & $0.41_{-0.18}^{+0.18}$ \\ 
B5   & I23 & 5.0 & 0.5 & Isot.  & 1384 & 95 & 0.06 & 0.09 & $0.44_{-0.16}^{+0.17}$ \\ 
B7   & I23 & 7.0 & 0.5 & Isot.  & 1517 & 97 & 0.06 & 0.06 & $0.61_{-0.17}^{+0.15}$ \\ 
B10   & I23 & 10.0 & 0.5 & Isot. & 1696 & 94 & 0.07 & 0.08 & $0.55_{-0.18}^{+0.18}$ \\ 
B15   & I23 & 15.0 & 0.5 & Isot. & 1894 & 92 & 0.08 & 0.06 & $0.69_{-0.16}^{+0.13}$ \\ 
AJ01   & H02 & 0.1 & 0.0 & Jeans  & 783 & 31 & 0.04 & 0.01 & $0.91_{-0.07}^{+0.04}$ \\ 
AJ05   & H02 & 0.5 & 0.0 & Jeans  & 789 & 38 & 0.04 & 0.02 & $0.81_{-0.11}^{+0.08}$ \\ 
AJ1   & H02 & 1.0 & 0.0 & Jeans  & 826 & 38 & 0.04 & 0.02 & $0.83_{-0.11}^{+0.08}$ \\ 
AJ2   & H02 & 2.0 & 0.0 & Jeans  & 880 & 41 & 0.04 & 0.06 & $0.75_{-0.15}^{+0.13}$ \\ 
AJ3   & H02 & 3.0 & 0.0 & Jeans  & 938 & 43 & 0.04 & 0.03 & $0.83_{-0.12}^{+0.08}$ \\ 
AJ5   & H02 & 5.0 & 0.0 & Jeans  & 997 & 45 & 0.05 & 0.08 & $0.79_{-0.15}^{+0.12}$ \\ 
AJ7   & H02 & 7.0 & 0.0 & Jeans  & 1061 & 48 & 0.05 & 0.03 & $0.8_{-0.14}^{+0.1}$ \\ 
AJ10   & H02 & 10.0 & 0.0 & Jeans & 1126 & 44 & 0.06 & 0.03 & $0.88_{-0.11}^{+0.07}$ \\ 
AJ15   & H02 & 15.0 & 0.0 & Jeans & 1243 & 36 & 0.06 & 0.05 & $0.7_{-0.13}^{+0.11}$ \\ 
BJ01   & I23 & 0.1 & 0.0 & Jeans & 773 & 37 & 0.03 & 0.01 & $0.88_{-0.08}^{+0.05}$ \\ 
BJ05   & I23 & 0.5 & 0.0 & Jeans  & 825 & 72 & 0.03 & 0.01 & $0.61_{-0.17}^{+0.14}$ \\ 
BJ1   & I23 & 1.0 & 0.0 & Jeans  & 917 & 93 & 0.03 & 0.02 & $0.34_{-0.18}^{+0.18}$ \\ 
BJ2   & I23 & 2.0 & 0.0 & Jeans  & 1116 & 120 & 0.04 & 0.03 & $0.63_{-0.15}^{+0.13}$ \\ 
BJ3   & I23 & 3.0 & 0.0 & Jeans  & 1275 & 136 & 0.04 & 0.04 & $0.28_{-0.14}^{+0.16}$ \\ 
BJ5   & I23 & 5.0 & 0.0 & Jeans  & 1481 & 147 & 0.05 & 0.04 & $0.38_{-0.17}^{+0.18}$ \\ 
BJ7   & I23 & 7.0 & 0.0 & Jeans  & 1679 & 142 & 0.05 & 0.05 & $0.32_{-0.14}^{+0.15}$ \\ 
BJ10   & I23 & 10.0 & 0.0 & Jeans  & 1826 & 147 & 0.06 & 0.05 & $0.41_{-0.17}^{+0.17}$ \\ 
BJ15   & I23 & 15.0 & 0.0 & Jeans  & 2080 & 150 & 0.07 & 0.06 & $0.46_{-0.15}^{+0.15}$ \\

\hline
    \end{tabular}
\renewcommand{\arraystretch}{1.0}
   \label{tab:model3}
   \end{center}
\end{table*}

\section{Besan\c{c}on model}\label{app:besancon}
To generate a synthetic stellar catalog representative of the solar neighborhood, we employed a simplified implementation of the Besan\c{c}on  model \citep{robin2003}. The model describes the Milky Way as a superposition of four distinct stellar populations (thin disk, thick disk, bulge, and halo), each characterized by its own spatial density profile and metallicity distribution function.

The thin disk and thick disk are both modeled as double-exponential profiles of the form $\rho(R,z) = \rho_0\,\exp[-(R-\mathcal{R}_\odot)/h_R]\,\exp(-|z|/h_z)$, where $R$ is the Galactocentric cylindrical radius and $z$ is the height above the Galactic plane. We adopt the Galactocentric distance of the Sun $\mathcal{R}_\odot = 8.122$ kpc \citep{gravity2018}. For the thin disk we adopt a radial scale length $h_R = 2.53$ kpc and a vertical scale height $h_z = 0.325$ kpc; for the thick disk, $h_R = 3.6$ kpc and $h_z = 0.9$ kpc \citep{robin2003}. The local density of the thick disk at the solar position is set to 10\% of that of the thin disk.

The stellar halo is represented by an oblate power-law profile \citep{juric2008},
$\rho(R,z) = \rho_0\,(\mathcal{R}_\odot/r_\mathrm{eff})^n$,
where $r_\mathrm{eff} = \sqrt{R^2 + (z/q)^2}$ is the elliptical radius, with power-law index $n = 2.44$, axis ratio $q = 0.76$, and a local normalisation of $\rho_0 = 0.15\%$ of the thin-disk density. The Galactic bar/bulge is included for completeness following the boxy Gaussian prescription of \citet{robin2012}, though its contribution is negligible at the Galactocentric distances sampled here ($\gtrsim 5$ kpc).

 Stars are drawn from the model within a heliocentric sphere of radius $d_\odot \leq 3$ kpc using a three-dimensional rejection-sampling scheme. At each trial position the total density is evaluated and a star is accepted with probability $\rho_\mathrm{tot}(x,y,z)/\rho_\mathrm{max}$, where $\rho_\mathrm{max}$ is the maximum density within the sampling volume, reached at the boundary of the sphere closest to the Galactic Centre. Each accepted star is then assigned to a population with probability proportional to that component's local density, and a metallicity $[\mathrm{Fe/H}]$ is drawn from the population's Gaussian metallicity distribution function. We assume average and standard deviation $\mu{}$, $\sigma{}=-0.07,\,0.18$ for the thin disk \citep{robin2003}, $-0.48,\,0.30)$ for the thick disk \citep{robin2003}, $-1.78,\,0.50$ for the halo \citep{robin2003}, and $0.00,\,0.40$ for the bulge \citep{robin2012}. Metallicities are converted to metal mass fractions via the standard relation $Z = Z_\odot\,10^{[\mathrm{Fe/H}]}$, adopting $Z_\odot = 0.014$. 

\section{Impact of the $\alpha{}$ parameter}\label{app:alpha}

\begin{figure*}
    \centering
    \includegraphics[width=\columnwidth]{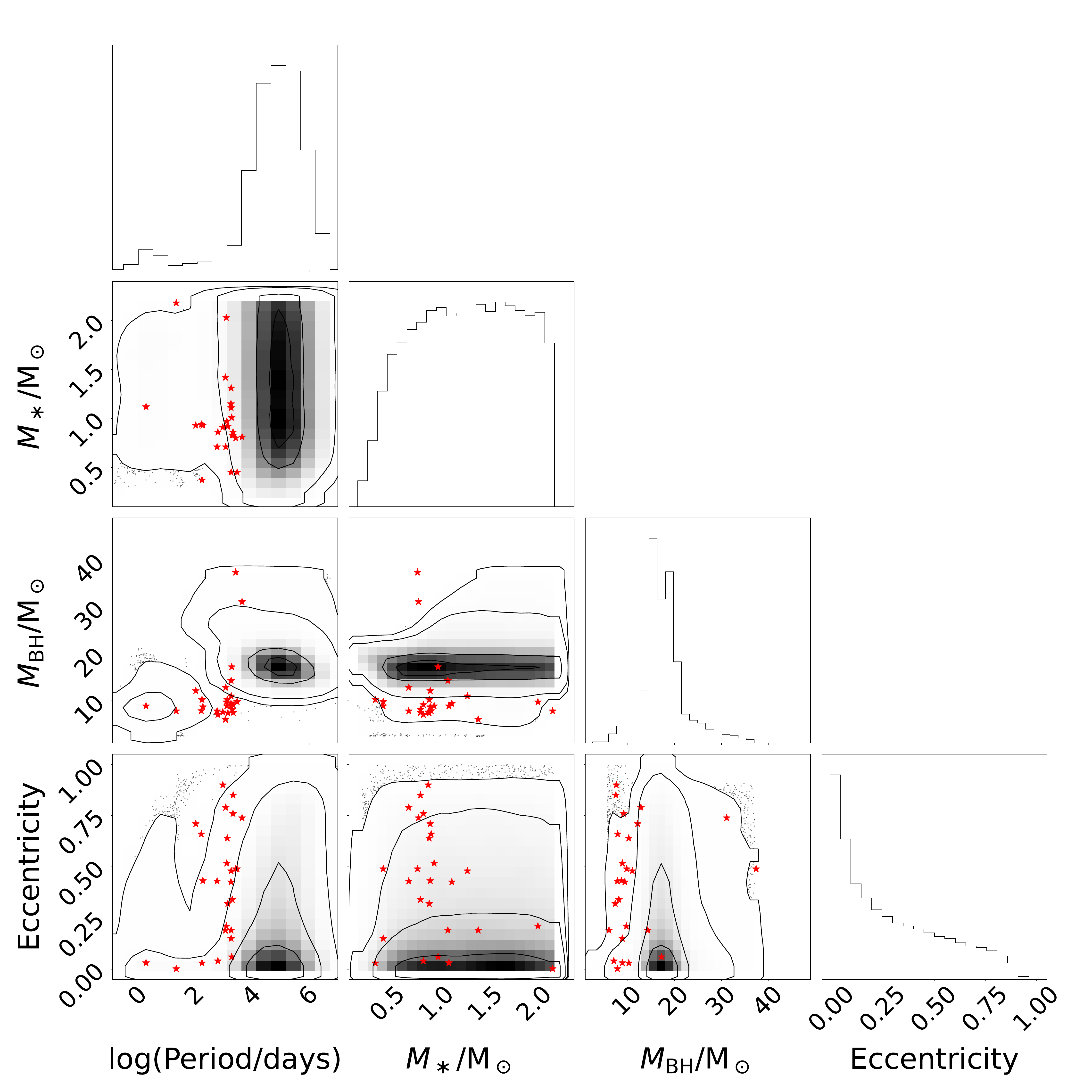}
    \includegraphics[width=\columnwidth]{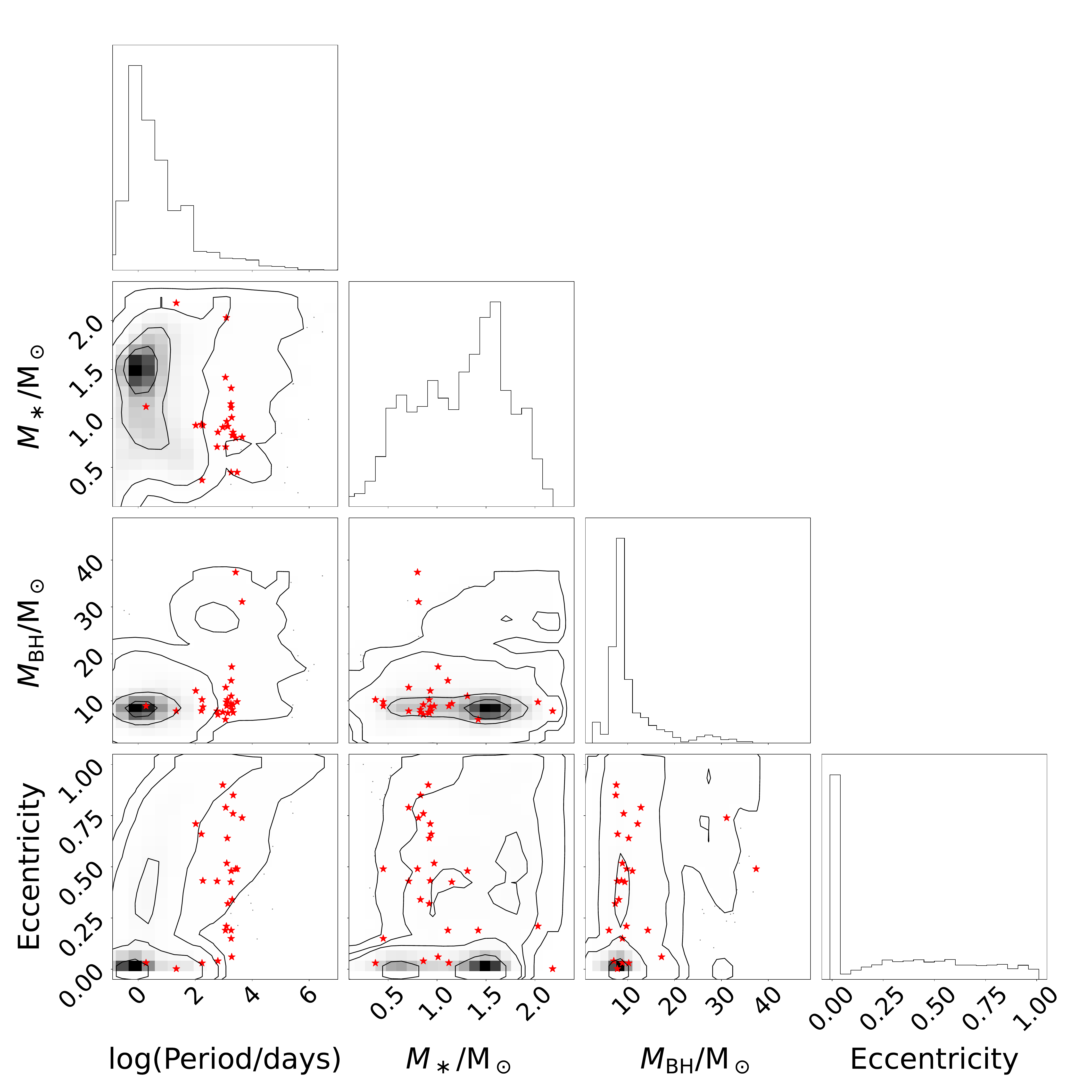}
    \caption{Intrinsic distributions of orbital period, eccentricity, $M_{\rm BH}$, and $M_\ast$ for model A01. This model is the same as A1 but with $\alpha{}=0.1$. We show $Z = 0.014$.   Left: WKs; right: SKs.}
    \label{fig:modA01o}
\end{figure*}

\begin{figure*}
    \centering
    \includegraphics[width=\columnwidth]{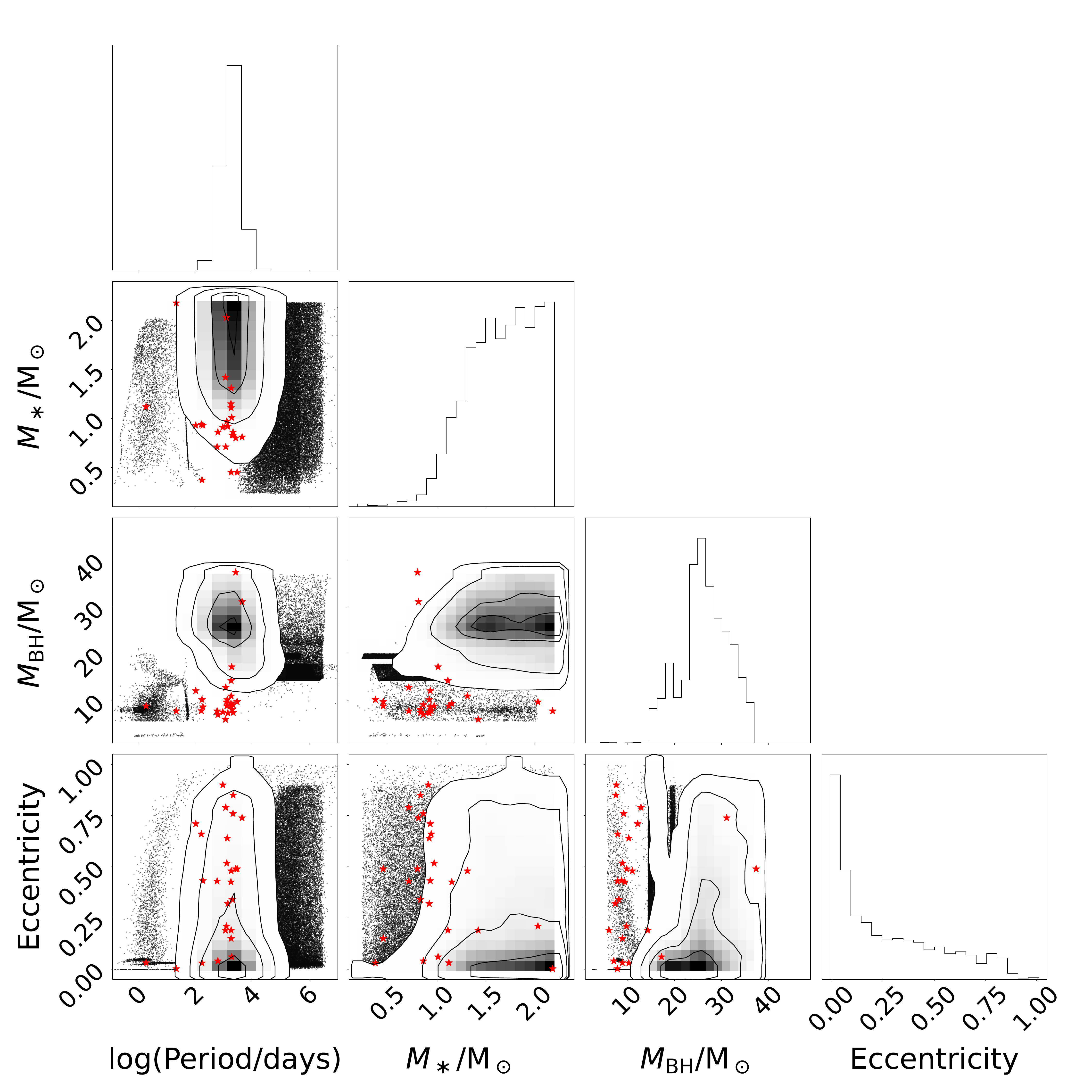}
    \includegraphics[width=\columnwidth]{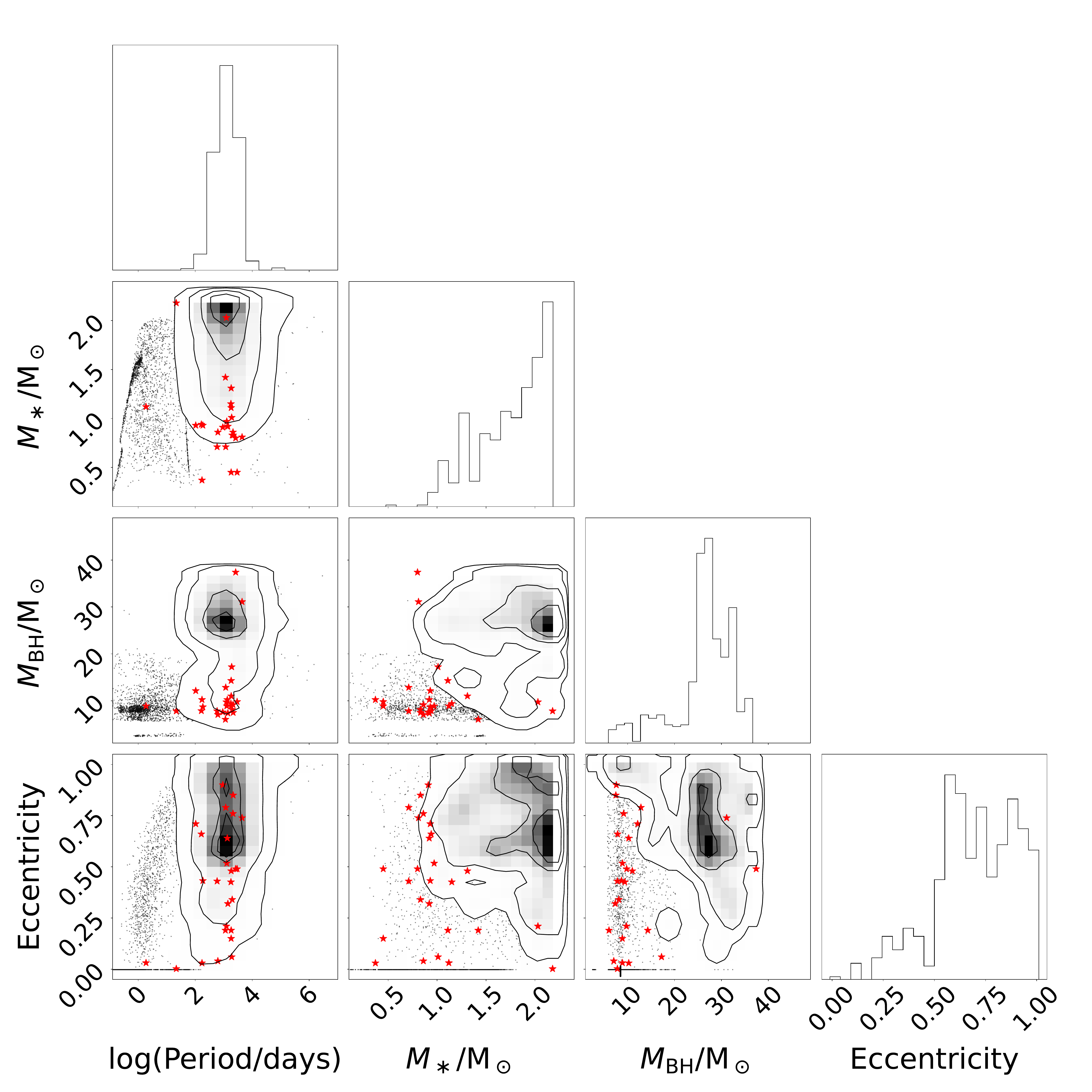}
    \caption{Same distributions as in  Fig.~\ref{fig:modA01o} (model A01), but weighted by visibility in \Gaia{} DR4. Left: WKs; right: SKs.}
    \label{fig:modA01}
\end{figure*}

\begin{figure*}
    \centering
    \includegraphics[width=\columnwidth]{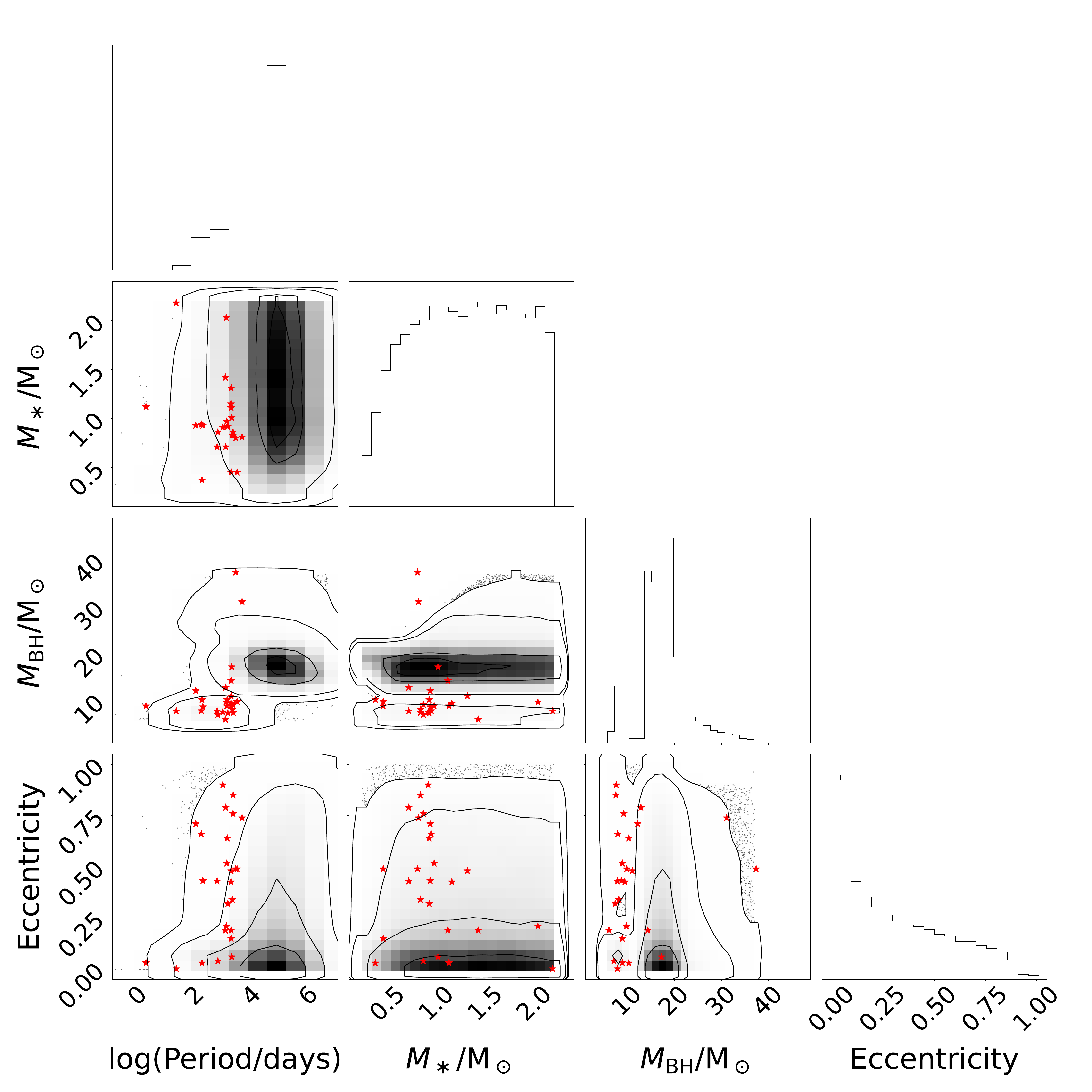}
    \includegraphics[width=\columnwidth]{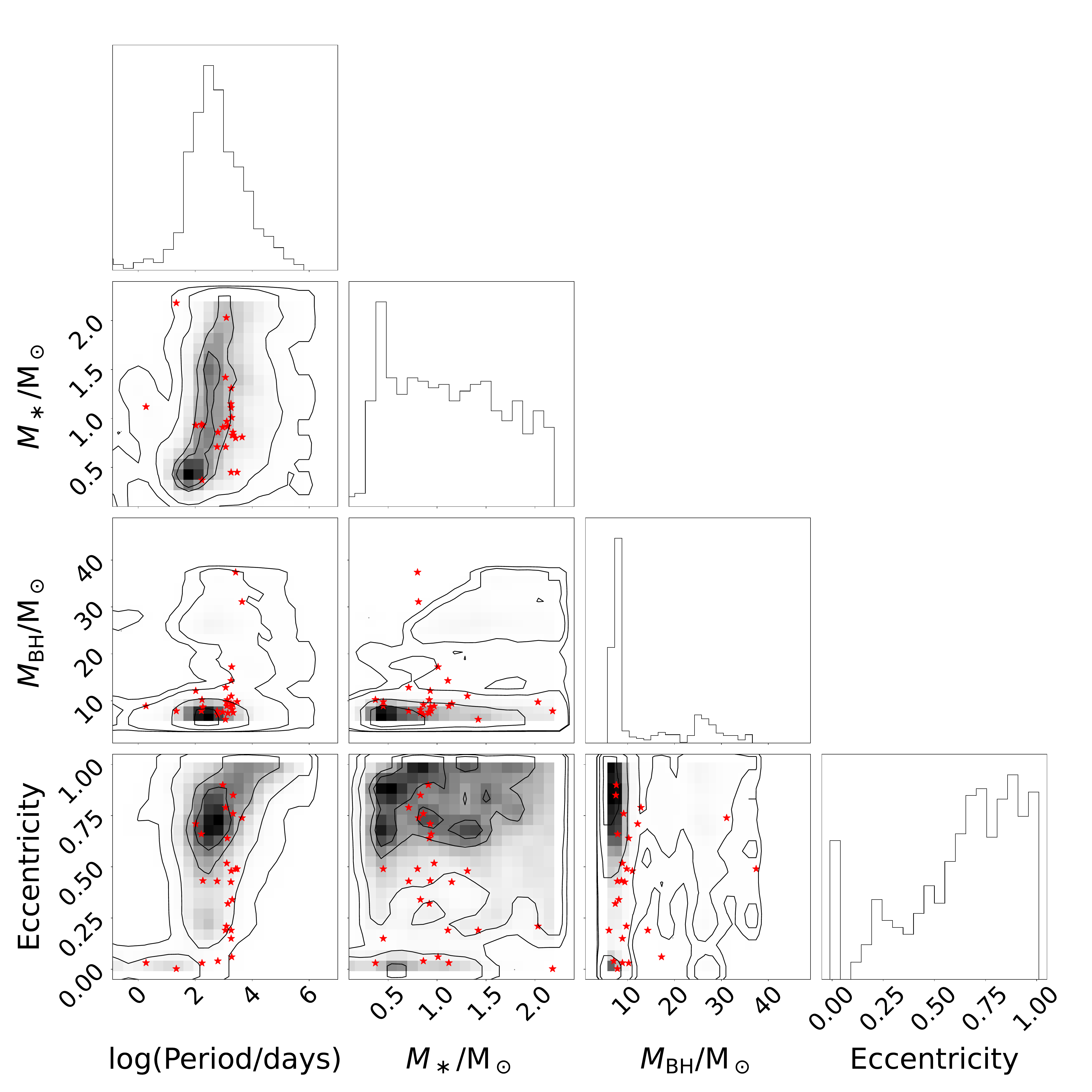}
    \caption{Intrinsic distributions of orbital period, eccentricity, $M_{\rm BH}$, and $M_\ast$ for model A10. This model is the same as A1 but with $\alpha{}=10$. We show $Z = 0.014$.   Left: WKs; right: SKs.}
    \label{fig:modA10o}
\end{figure*}

\begin{figure*}
    \centering
    \includegraphics[width=\columnwidth]{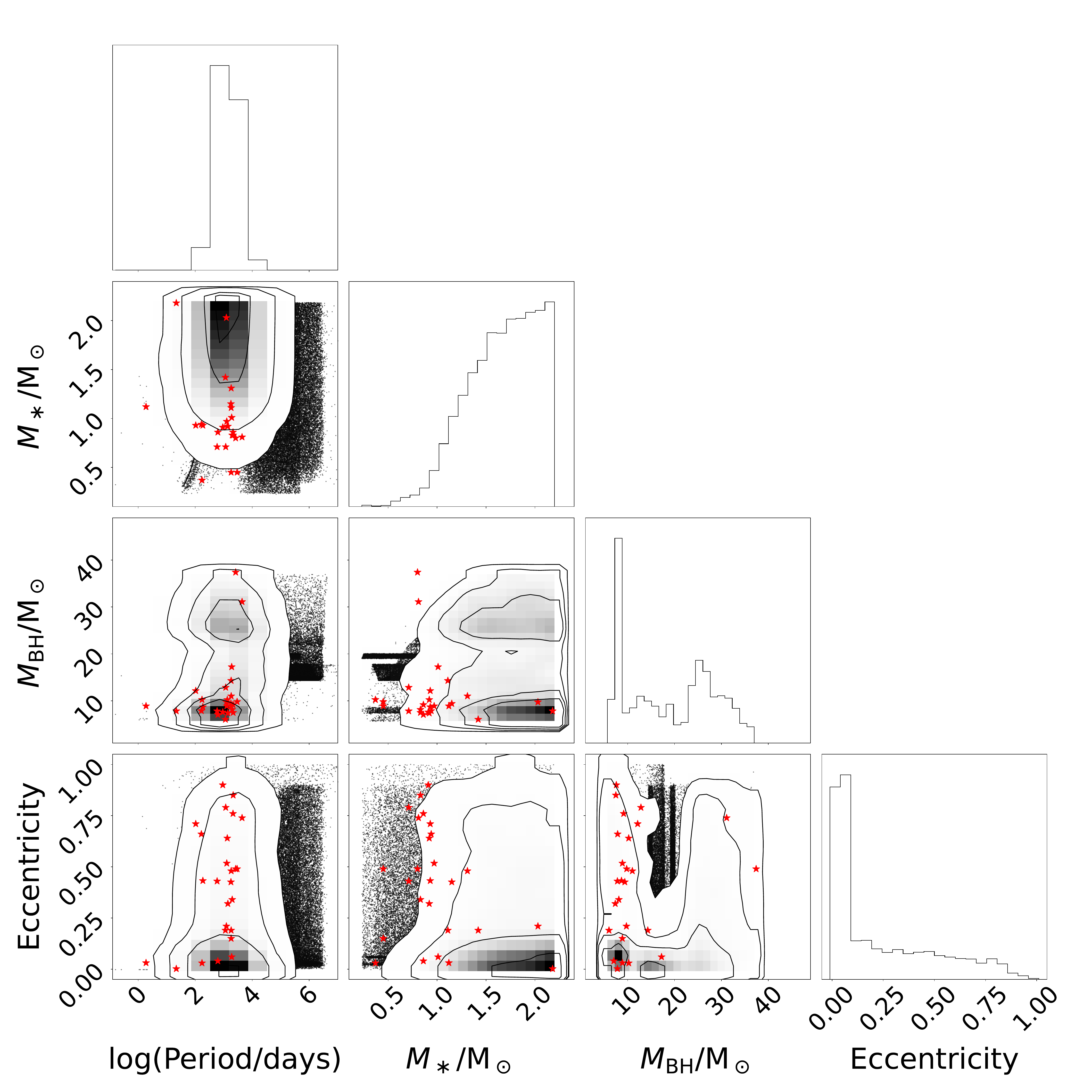}
    \includegraphics[width=\columnwidth]{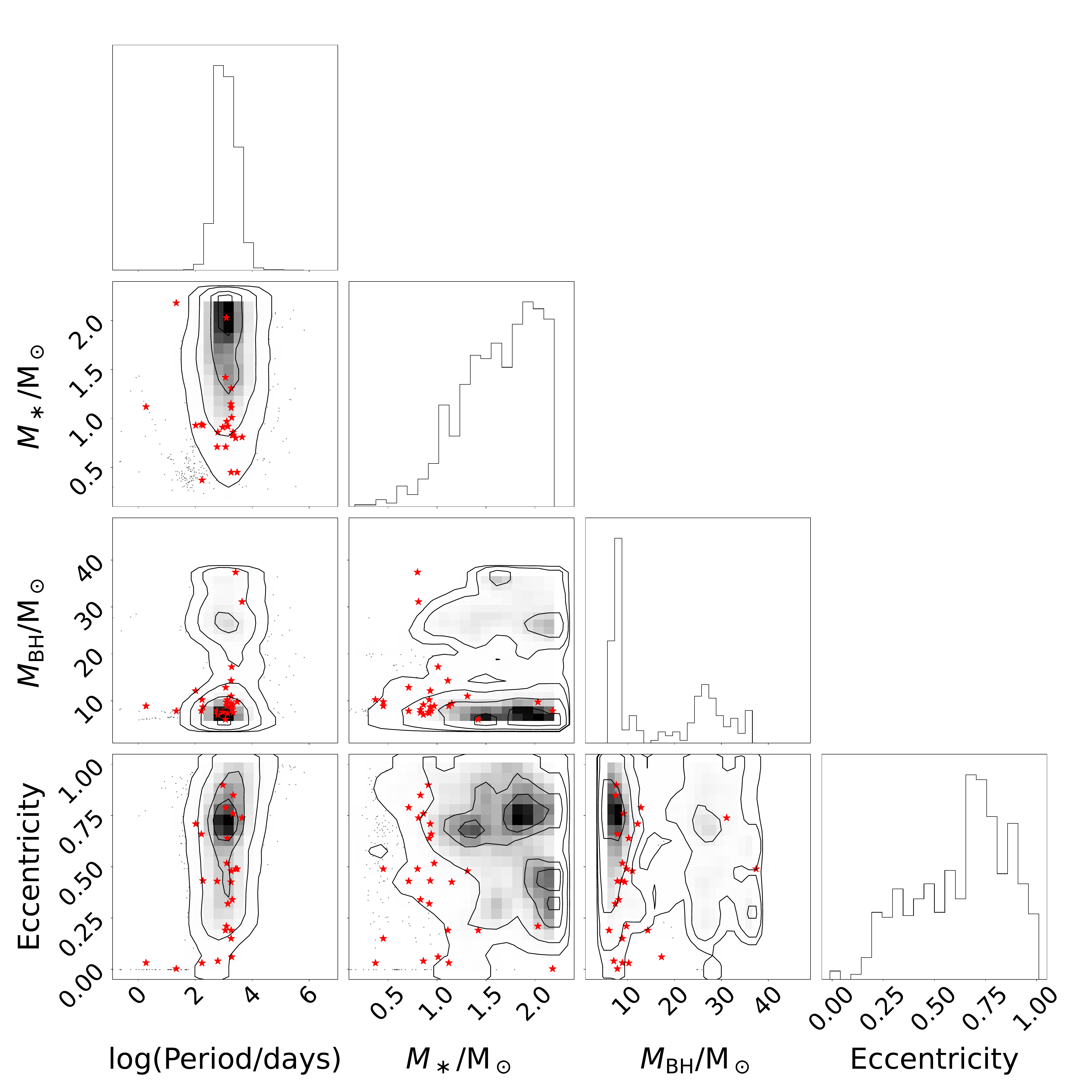}
    \caption{Same distributions as in  Fig.~\ref{fig:modA10o} (A10), but weighted by visibility in \Gaia{} DR4. Left: WKs; right: SKs.}
    \label{fig:modA10}
\end{figure*}

The common-envelope efficiency parameter $\alpha{}$ has an important impact on the range of orbital periods and on the number of systems that survive interactions in the early evolutionary stages, especially for the SK models. In contrast, the bulk of the dormant BH population in the WK models is not affected by $\alpha{}$ because it is composed of systems with $P>10^4$ days, which do not undergo Roche-lobe overflow during their lives. Figures~\ref{fig:modA01o} (intrinsic population) and \ref{fig:modA01} (only the systems detectable by \Gaia{}) show model A01, which is the same as model A1  but with $\alpha=0.1$ instead of $\alpha=1$. Similarly, Figs.~\ref{fig:modA10o} (intrinsic population) and \ref{fig:modA10} (only the systems detectable by \Gaia{}) show model A10, which is the same as model A1 but with $\alpha=10$. These two extreme models braket the impact of $\alpha{}$.

In model A01, especially in the case of SKs, the dormant systems tend to be squeezed to shorter orbital periods and lower orbital eccentricities than in model A1, because the semi-major axis of the interacting systems shrinks even more if $\alpha{}$ is smaller. Moreover, Tables~\ref{tab:model1}, \ref{tab:model2}, and \ref{tab:model3} show that the overall number of dormant BHs is lower for $\alpha=0.1$ than for $\alpha=1$ because more systems merge during the early mass-transfer phases. 

In contrast, assuming $\alpha{}=10$ with SKs (A10 SK, Fig.~\ref{fig:modA10o}) shifts the bulk of the orbital periods to larger values, because orbital shrinking during a common-envelope phase is very limited (essentially a comon-envelope phase behaves as a stable mass transfer phase). In model A10 SK, the orbital period distribution actually peaks in the range where most \Gaia{} BHs lie. The intrinsic number of dormant systems in model A10 SK is a factor of two lower than that of model A1 SK at solar metallicity. However, the number of detectable systems is almost the same for A10 SK and A1 SK, because most of the A10 SK systems have orbital periods inside the region where the probability of detection by \Gaia{} is maximum (see Tables~\ref{tab:model1}, \ref{tab:model2}, and \ref{tab:model3}). 

Overall, the differences among models with a different value of $\alpha{}$ become less important when we consider only the detectable systems rather than the intrinsic population. Possibly, the most important difference among detectable populations concerns the BH mass. In the models with  $\alpha{}\ll{}1$, the detectable mass function peaks around $20-30$ M$_\odot$  for both the SK and the WK case, because most of the $8-9$ M$_\odot$ BHs have orbital period $<10$ days. In contrast, in the models with $\alpha\gg{}1$ the detectable mass function peaks at $\sim{8}$ M$_\odot$ even in the WK case, because  the lighter BHs have --on average-- shorter orbital periods.

\section{Impact of stability criteria}\label{app:qc}

\begin{figure*}
    \centering
    \includegraphics[width=\columnwidth]{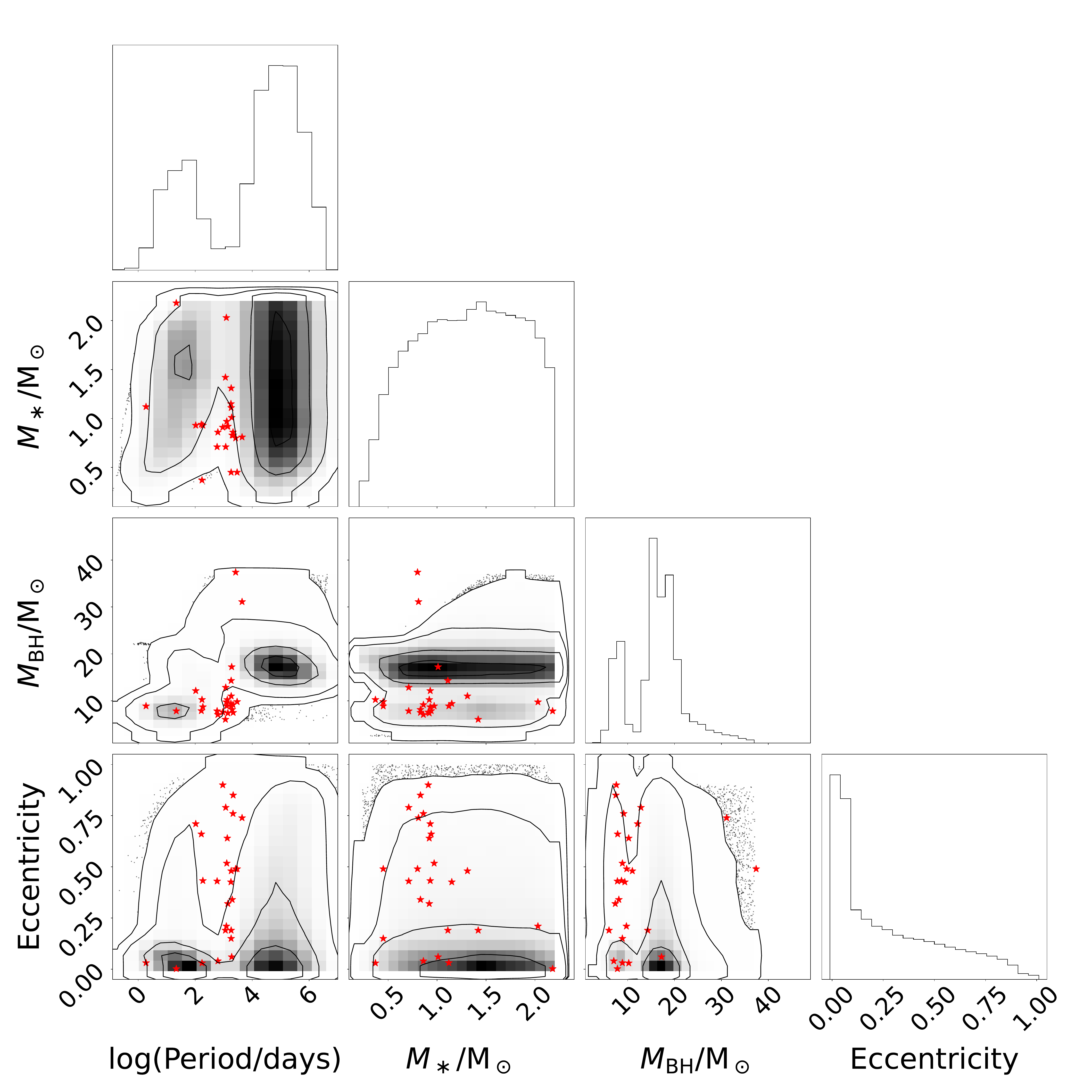}
        \includegraphics[width=\columnwidth]{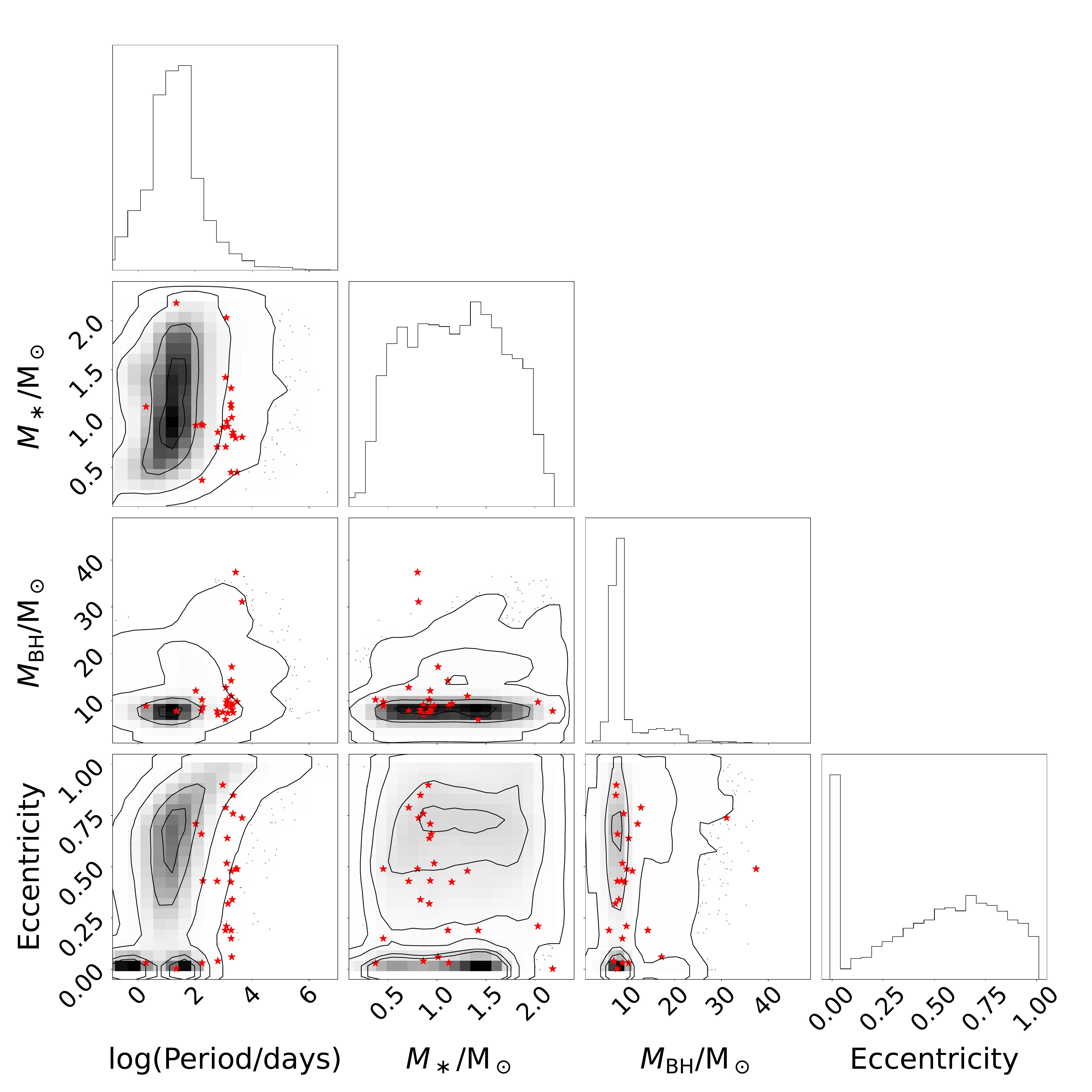}
    \caption{Intrinsic distributions of orbital period, eccentricity, $M_{\rm BH}$, and $M_\ast$  for model B1.  We show  $Z = 0.014$. Left: WKs; right: SKs.
    }
    \label{fig:modB1o}
\end{figure*}
\begin{figure*}
    \centering
    \includegraphics[width=\columnwidth]{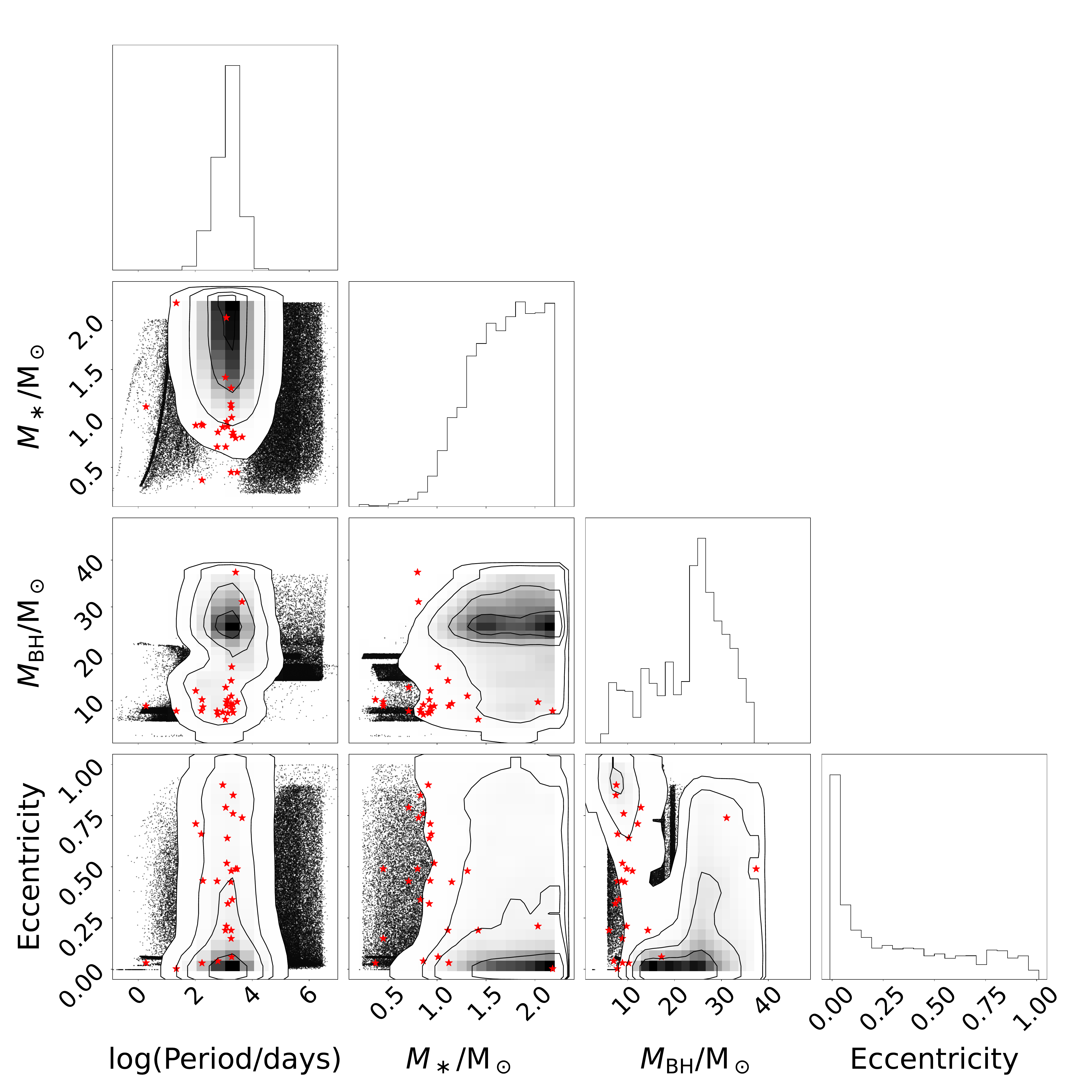}
      \includegraphics[width=\columnwidth]{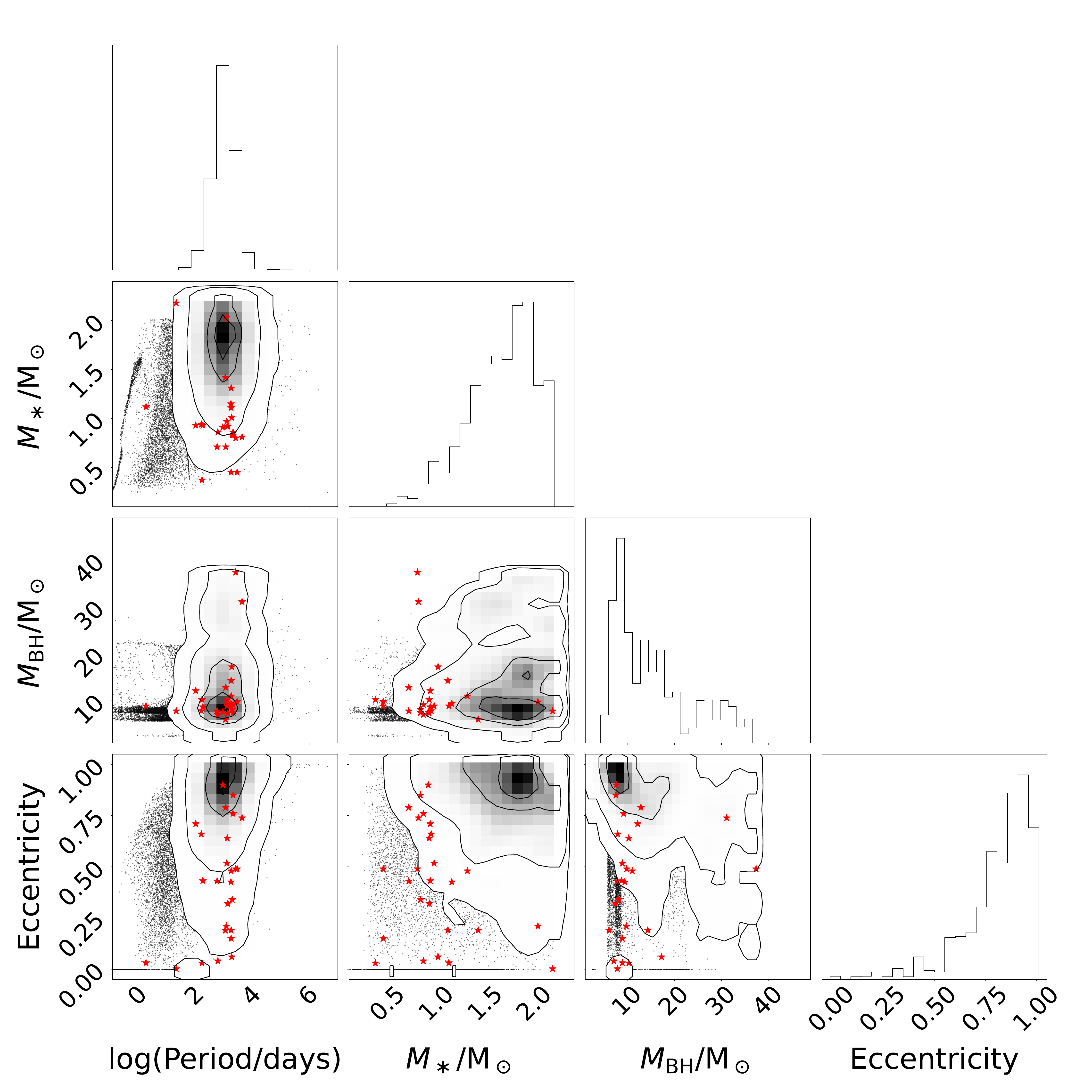}
    \caption{Same distributions as in  Fig.~\ref{fig:modB1o} (model B1), but weighted by visibility in \Gaia{} DR4.  Left: WKs; right: SKs.
    }
    \label{fig:modB1}
\end{figure*}

In the models of sets B and BJ, we have considered different stability criteria for donor stars that are in the  main sequence and Hertzsprung gap (default criteria in \citealt{iorio2023}): we force a mass-transfer episode to  always be stable in such cases, regardless of the mass ratio (Tab.~\ref{tab:qc}). The idea is that massive main sequence and Hertzsprung gap stars have radiative envelopes. Overall, this leads to a  higher number of systems that do not merge and survive common-envelope evolution boosting the number of detectable systems by a factor of $2-3$ at high metallicity (Table~\ref{tab:model1}). Interestingly, if we restrict our attention to the most metal-poor systems, the number of detectable systems does not change much for set B compared to set A (Table~\ref{tab:model2}). At low metallicity, where massive stars do not self-strip, most dormant compact object binaries arise from mass-transfer episodes in which the donor is already a giant star: changes in the stability criteria of main-sequence donors have negligible effects. Overall, the properties of detectable systems are not appreciably affected by this assumption (Figs.~\ref{fig:modB1o} and \ref{fig:modB1}).

\section{Impact of mass transfer efficiency and angular-momentum transport}\label{app:fa}

\begin{figure*}
    \centering
    \includegraphics[width=\columnwidth]{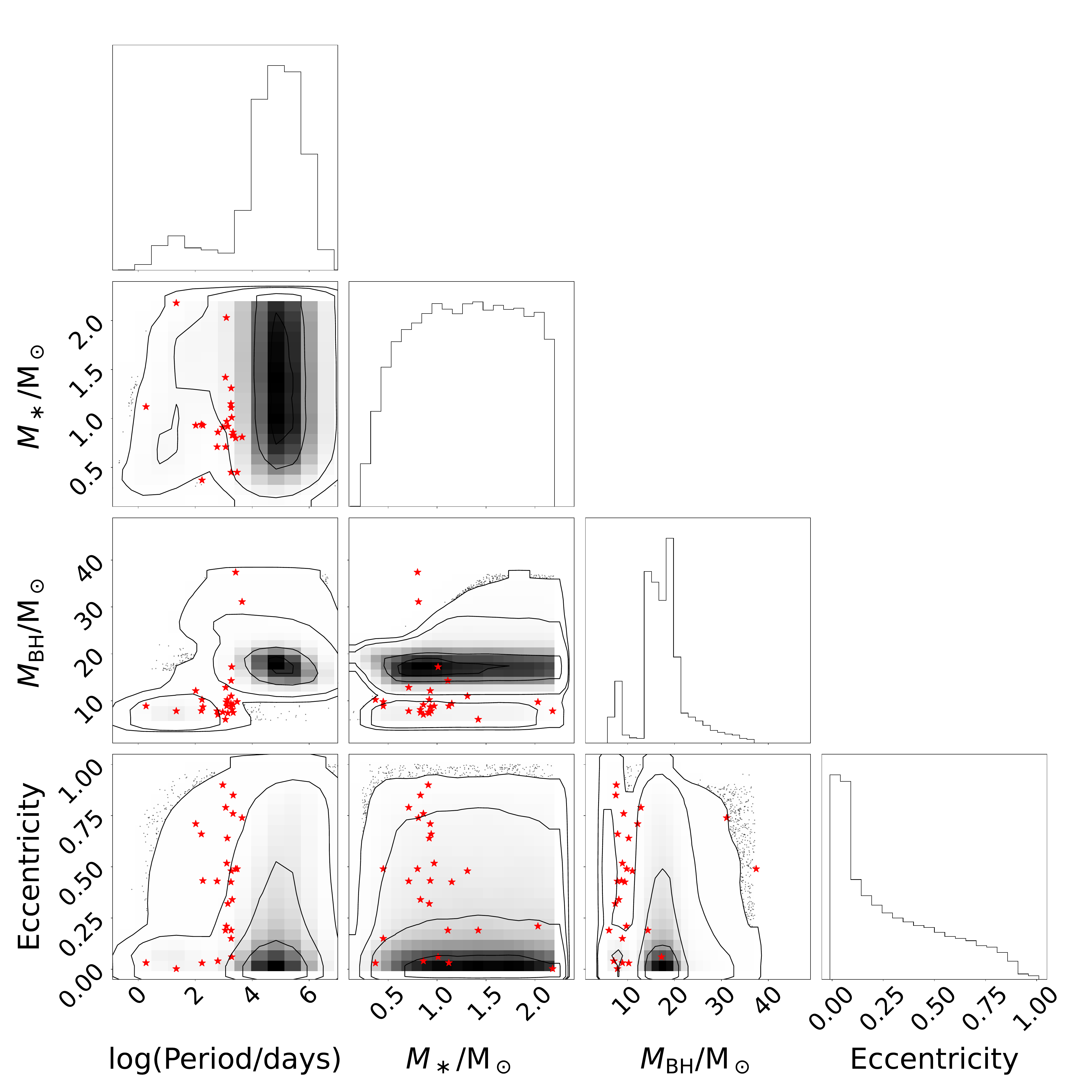}
        \includegraphics[width=\columnwidth]{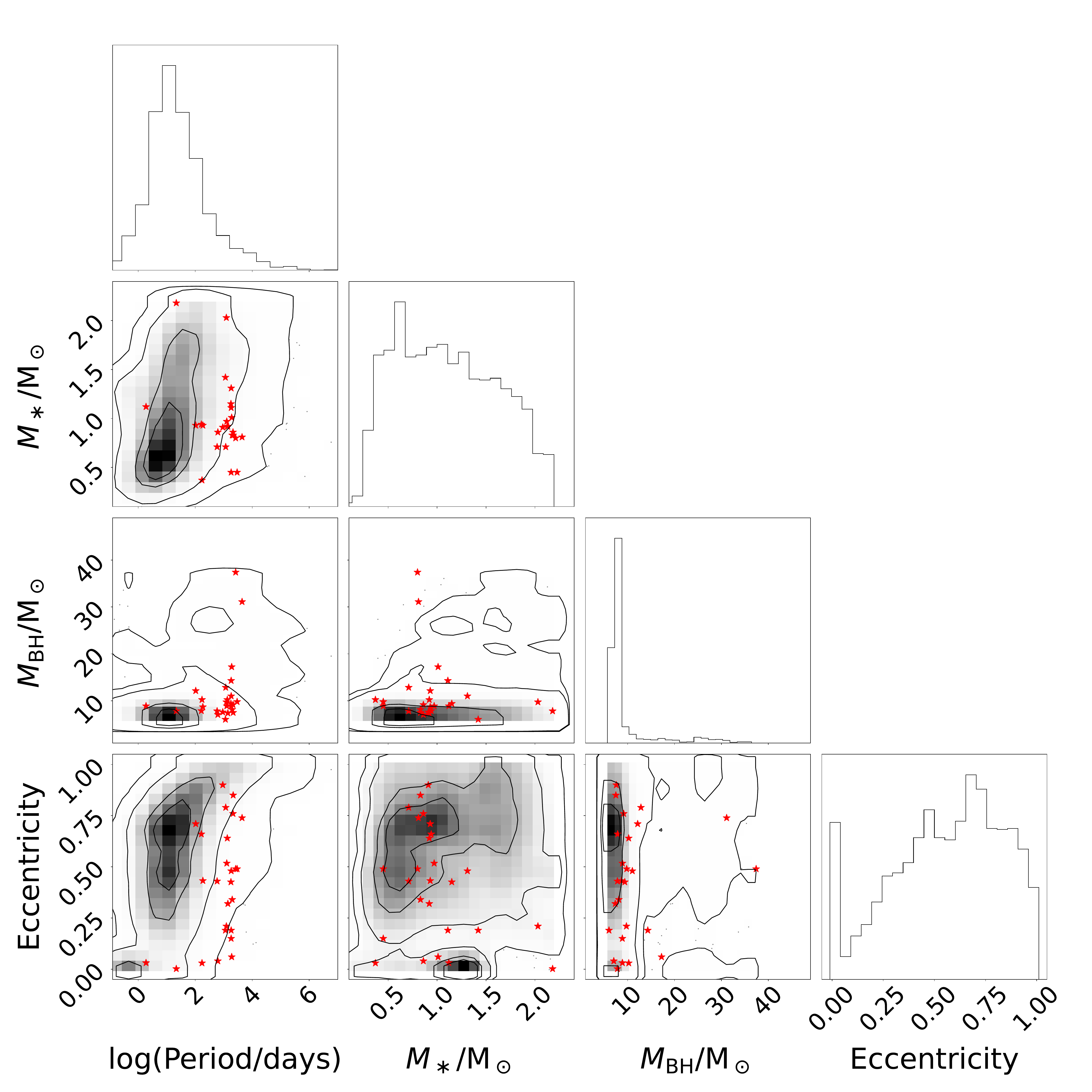}
    \caption{Intrinsic distributions of orbital period, eccentricity, $M_{\rm BH}$, and $M_\ast$  for model AJ1 ($f_{\rm a}=0$, Jeans mode).  We show $Z = 0.014$. Left: WKs; right: SKs.
    }
    \label{fig:modAJ1o}
\end{figure*}

\begin{figure*}
    \centering
    \includegraphics[width=\columnwidth]{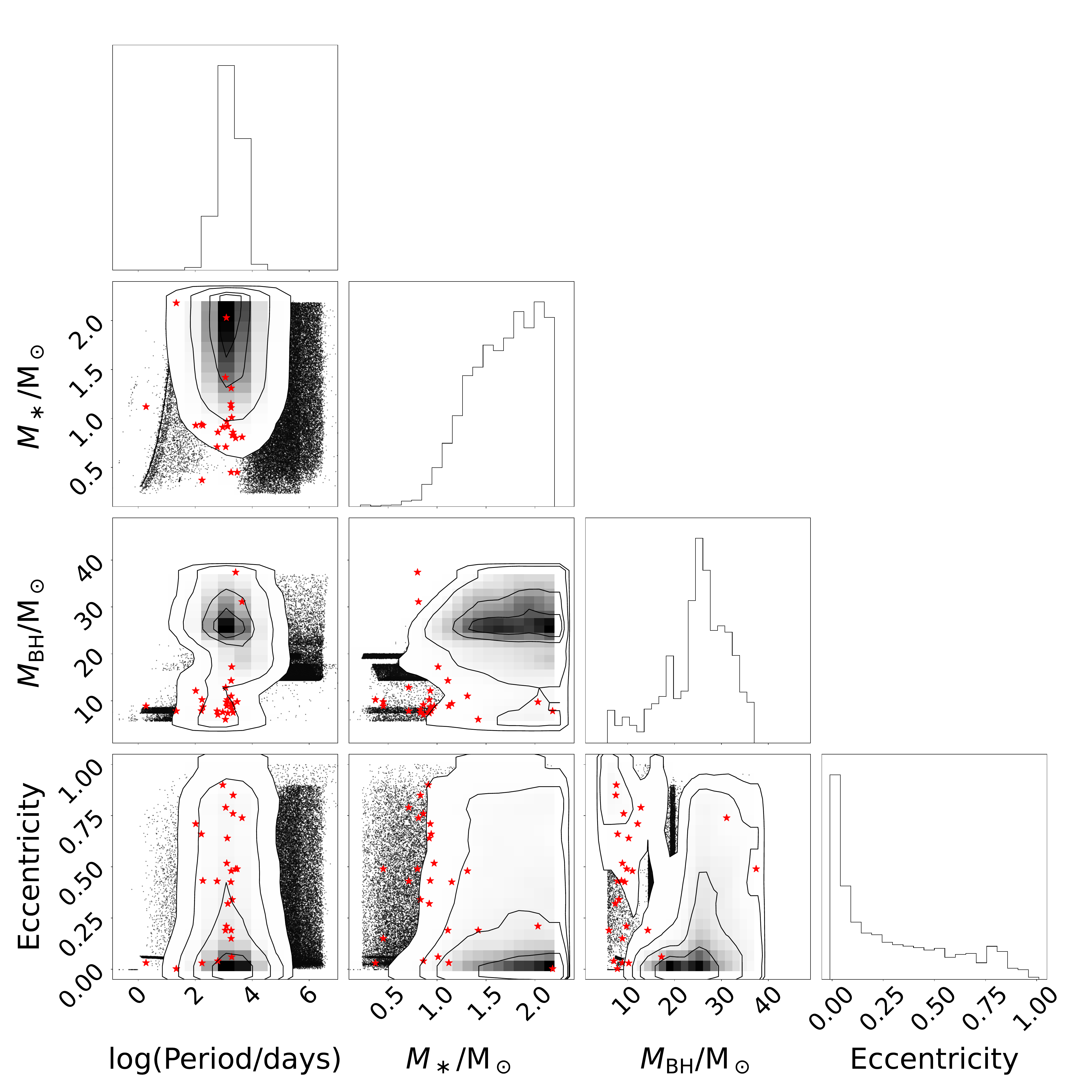}
        \includegraphics[width=\columnwidth]{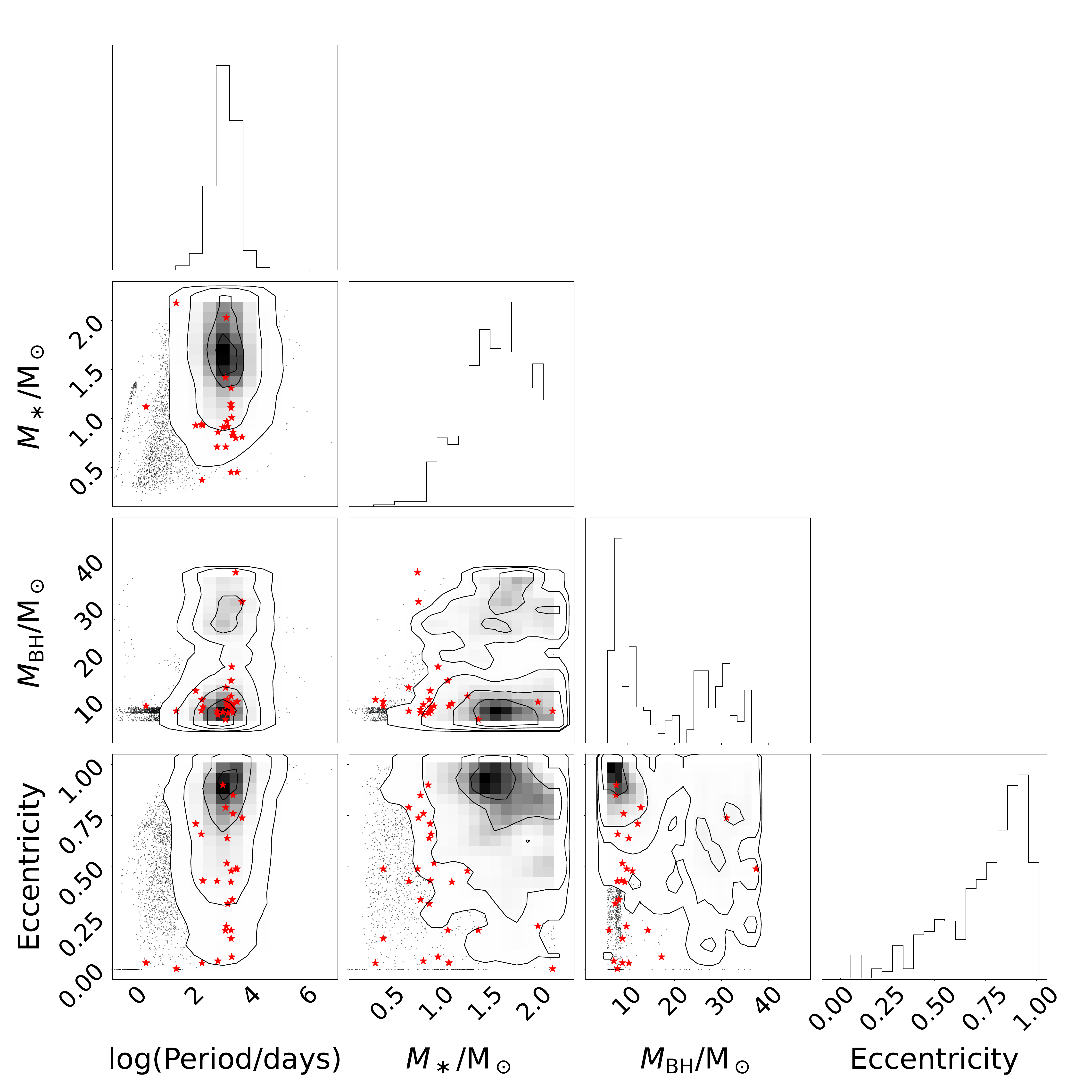}
    \caption{Same distributions as in  Fig.~\ref{fig:modAJ1o} (model B1), but weighted by visibility in \Gaia{} DR4.  Left: WKs; right: SKs.
    }
    \label{fig:modAJ1}
\end{figure*}

Our models of set AJ (BJ) are the same as the corresponding models of set A (B) but assuming that Roche-lobe overflow mass transfer is completely non conservative ($f_{\rm a}=0$) and that mass is lost as a wind from the surface of the donor (Jeans mode). This results in less orbital shrinking than models assuming isotropic re-emission, often preventing a merger of the system. Indeed, models AJ and BJ produce a larger number of dormant compact-object binaries especially at high metallicities, in  both the SK and WK models (Table~\ref{tab:model1}).

\end{appendix}

\end{document}